\documentclass[runningheads]{llncs}
\usepackage{amsmath} 
\usepackage{graphicx}
\usepackage[T1]{fontenc}
\usepackage{pxfonts}
\usepackage{doi}

\def\calP{\mathcal{P}}

\def\Ed{\mathrm{E}d}
\spnewtheorem*{outline}{Outline}{\bfseries}{\normalfont}
\newtheorem{observation}{Observation}
\makeatletter
\renewcommand\subsubsection{\@startsection{subsubsection}{3}{\z@}%
                                     {-3.25ex\@plus -1ex \@minus -.2ex}%
                                     {-1.5ex \@plus -.2ex}
                                     {\normalfont\normalsize\bfseries}}
\makeatother
\usepackage{fullpage}

\begin{document}

\title{Computing the center of $k$ uncertain points on Trees\thanks{This research was supported in part by U.S. National Science Foundation under Grant CCF-2339371.}
}

\author{Susu Yang\and Jingru Zhang}
\authorrunning{S. Yang and J. Zhang}

\institute{Cleveland State University, Cleveland, Ohio 44115, USA\\
\email{s.yang14@vikes.csuohio.edu, j.zhang40@csuohio.edu}}

\maketitle  
\begin{abstract}
In this paper, we study a variant of the one-center problem for uncertain points on a tree. The input consists of an edge-weighted tree $T=(V,E)$, a set $\calP$ of $n$ weighted uncertain points, and an integer $k \le n$. Each uncertain point $P_i$ is associated with $m_i$ intervals—each lying within an edge of $T$—and the probability of its appearing in each interval follows a given uniform distribution. The goal is to find a point on $T$ so as to minimize the maximum weighted expected distance of $k$ uncertain points of $\calP$ to the point. To the best of our knowledge, this problem has not previously been studied for uncertain points on trees, including paths. We present exact $O\bigl(|T| + M\log M\log^2 n + n\log^2 M\log n + n^2\log n\log M\bigr)$-time algorithms for the problem and the discrete version (where each uncertain point $P_i$ appears at $m_i$ single points of $T$ with specified probabilities), where $|T|$ is the number of its vertices and $M$ is the total number of appearance intervals or points of all uncertain points of $\calP$, i.e., $M = \sum_{i=1}^n m_i$. In addition, we give an $O(M\log M + n\log^2 n)$-time algorithm for the case where $T$ is a path.
\end{abstract}

\section{Introduction}\label{sec:intro}
Facility location problems on customers with probabilistic locations have attracted growing attention due to the inherent uncertainty in collected demand data~\cite{ref:ChiuTh87,ref:ChauUn06,ref:HuangSt17,ref:WangAn16,ref:WangCo19,ref:AlipourAp20,ref:AlipourIm21}. Motivated by resource constraints, a variant of the fundamental one-center model has also been studied~\cite{ref:ZhangTh25,ref:EfratCo94,ref:Har-PeledSm05,ref:ChanSm21}, in which the facility is required to serve only a specified number of customers rather than all of them. In this paper, we study this variant for uncertain points on a tree network, where each uncertain point models a customer whose location is uniformly distributed over a given finite set of intervals along the edges of the tree—generalizing the tree-network interval distribution model of~\cite{ref:ChiuTh87}.

Let $T = (V, E)$ be an edge-weighted tree of size $\vert{}T\vert{}$. For any two vertices $u, v \in V$, we denote the edge between them by $e(u, v)$ and its length by $\overline{e(u, v)}$. Treating each edge as a line segment allows us to refer to points and intervals along it. A deterministic point $x$ on an edge $e(u, v)$ is represented by the tuple $(u, v, t(x))$, where $t(x)$ is the distance from $u$ to $x$ along $e(u, v)$. For any two points $x$ and $y$ in $T$, their distance $d(x, y)$ is the length of the (shortest) path $\pi(x, y)$; when $x$ and $y$ lie on the same edge, $\pi(x, y)$ is also called an interval on that edge and is denoted by $[x, y]$.

An uncertain point on $T$ is a point whose exact location is unknown and follows a probability density function. Specifically, let $\mathcal{P} = \{P_1, \dots, P_n\}$ be a set of $n$ weighted uncertain points in $T$. Each $P_i \in \mathcal{P}$ is associated with a collection $\mathbb{I}_i$ of $m_i$ pairwise disjoint intervals $I_{i,1}, \dots, I_{i,m_i}$ in $T$ and $m_i$ positive density values $f_{i,1}, \dots, f_{i,m_i}$ such that $P_i$ occurs in $I_{i,j}$ with uniform density $f_{i,j}$, satisfying $\sum_{j=1}^{m_i} \int_{x \in I_{i,j}} f_{i,j}\,dx = 1$. For each $j \in [m_i]$ (where $[m_i] = \{1, \dots, m_i\}$), we write $I_{i,j} = [l_{i,j}, r_{i,j}]$; note that an edge of $T$ may contain multiple appearance intervals of $P_i$. 
In addition, each $P_i \in \mathcal{P}$ has a weight $w_i \ge 0$. The distance from $P_i$ to any point $y\in T$ is the \textit{expected} version, denoted by $\Ed(P_i, x)$, and it is defined as:$$\Ed(P_i,x) = \sum_{j=1}^{m_i}\int_{I_{i,j}} f_{i,j}\cdot d(x,y) dx$$

Given an integer $k \in [n]$, let $\mathcal{P}_k$ denote an arbitrary subset of $k$ distinct uncertain points in $\mathcal{P}$, and let $\mathbb{P}^k$ be the family of all size-$k$ subsets of $\mathcal{P}$. Our goal is to find a point $x \in T$ that minimizes$$\Phi(x) = \min_{\mathcal{P}_k \in \mathbb{P}^k} \max_{P_i \in \mathcal{P}_k} \bigl\{ w_i \cdot \mathrm{Ed}(P_i, x) \bigr\}.$$

When $k = n$, this problem reduces to the one-center problem for uncertain points—namely, minimizing $\max_{P_i \in \mathcal{P}} \{ w_i \cdot \Ed(P_i, x) \}$. 
Our model is therefore a generalization of the uncertain one-center problem, 
which we refer to as the \textit{partial one-center} problem.

In the discrete setting, each $P_i \in \mathcal{P}$ follows a discrete probability distribution over $m_i$ points $p_{i,1}, \dots, p_{i,m_i} \in T$ (so each interval $I_{i,j}$ degenerates to $p_{i,j}$), yielding $\Ed(P_i, x) = \sum_{j=1}^{m_i} f_{i,j} \cdot d(p_{i,j}, x)$ for all $x \in T$. We refer to the partial one-center problem on uncertain points with discrete probability distributions as the \emph{discrete} version; this version is a special case of the above setting referred to as the \emph{continuous} version.

The partial one-center problem has been studied for deterministic points on a tree—that is, the discrete version with $m_i = 1$ for every $i \in [n]$, referred to as the \emph{deterministic} version—for which an exact $O(\vert{}T\vert{}\log^2\vert{}T\vert{}\log k)$-time algorithm is known~\cite{ref:ZhangTh25}. However, to the best of our knowledge, no algorithm has been proposed for the partial one-center problem on uncertain points on a tree, even for the special cases where $k = n$, the distribution is discrete ($m_i > 1$), or the underlying tree is a path. 

In this paper, we present the first exact algorithms for the partial one-center problem on $n$ uncertain points on a tree, including the discrete version and the special case of $T$ being a path. 

\subsection{Related Work} 
For deterministic points, as noted above, exact algorithms have been proposed 
for the partial one-center problem on a tree and in the plane~\cite{ref:ZhangTh25,ref:EfratCo94,ref:Har-PeledSm05,ref:ChanSm21}; to the best of our knowledge, this is the only prior work on this problem for graphs. However, the special case $k = n$ for deterministic points (i.e., the deterministic one-center problem) and the general $p$-center problem have been extensively studied in the literature. On a path, the weighted one-center of $n$ points can be found in $O(n)$ time~\cite{ref:ChenEf15}. On a tree, Megiddo~\cite{ref:MegiddoNe83} presented a linear-time prune-and-search algorithm for the deterministic one-center problem. Ben-Moshe et al.~\cite{ref:Ben-MosheEf07} refined Megiddo's prune-and-search scheme~\cite{ref:MegiddoNe83} to solve the one-center problem on cactus graphs in $O(\vert{}E\vert{} + \vert{}V\vert{}\log \vert{}V\vert{})$ time, while Kariv and Hakimi~\cite{ref:KarivAnC79} solved it on vertex-weighted graphs in $O(\vert{}E\vert{}\cdot\vert{}V\vert{}\log \vert{}V\vert{})$ time given the distance matrix. For exact algorithms for the general $p$-center problem on various graph classes, see~\cite{ref:KarivAnC79,ref:BhattacharyaIm14,ref:ChenEf15,ref:WangAn21,ref:BhattacharyaAS26}.

For uncertain points, no prior work has addressed the partial one-center problem on trees except in the special case $k = n$, i.e., the one-center problem. Wang and Zhang~\cite{ref:WangAn16} studied the one-center problem on a path and gave a prune-and-search algorithm running in $O(M)$ time, where $M = \max_{i=1}^{n} m_i$. On trees, they subsequently gave an optimal $O(\vert{}T\vert{} + M)$-time algorithm for the discrete case with $k = n$~\cite{ref:WangCo17}; however, no previous algorithm has solved the problem for uncertain points with multiple appearance intervals in $T$. Hu et al.~\cite{ref:HuCo23} extended the prune-and-search framework~\cite{ref:WangCo17} to solve the discrete one-center problem for uncertain points on cactus graphs, and Xu and Zhang~\cite{ref:XuTh26} presented the first exact algorithms for the discrete one-center problem on undirected graphs. For exact algorithms for the general discrete $p$-center problem on uncertain points on paths, trees, and undirected graphs, see~\cite{ref:WangOn15,ref:WangCo19,ref:XuTh26}.

\subsection{Our Approach} 
Let $\lambda^*$ be the optimal objective value of the problem. A key observation is that for each $P_i \in \calP$ and any path in $T$, the function $\Ed(P_i, x)$ is unimodal and piecewise of complexity $O(m_i)$: as $x$ moves along the path from one end to the other, $\Ed(P_i, x)$ first monotonically decreases and then monotonically increases, and its graph consists of $O(m_i)$ parabolic pieces. This property underpins our feasibility test, which decides for any given $\lambda$ whether there exists a point on $T$ with objective value at most $\lambda$—equivalently, a point covering at least $k$ uncertain points under $\lambda$. 
If yes, $\lambda \ge \lambda^*$, and otherwise $\lambda < \lambda^*$. Using this observation, we identify a set of $O(n)$ candidate points on $T$ such that at least one achieves objective value at most $\lambda$ if and only if $\lambda \ge \lambda^*$.

To compute this set, we apply the \emph{connector-bounded decomposition}~\cite{ref:WangCo19} to recursively decompose $T$. Storing the intermediate subtrees produces a decomposition tree $\Gamma$ of degree $O(1)$, where each node corresponds to a subtree of $T$. By collecting and computing auxiliary information for each node's subtree, we find the \emph{median} of every uncertain point $P_i$—the point minimizing $w_i\Ed(P_i, x)$—and build a data structure supporting two queries for any index $i \in [n]$: retrieving the edge function $\Ed(P_i, x)$ on a given edge, and evaluating $w_i\Ed(P_i, y)$ at a given point $y \in T$. This yields an $O(M + n\log^2 M)$-time procedure for computing the $O(n)$-point candidate set.

Next, we augment $T$'s subtrees in nodes of $\Gamma$ to build a data structure for the \emph{coverage-counting query}: given any point $y \in T$, return the number of uncertain points whose weighted expected distance to $y$ is at most $\lambda$. Using this structure, we can check whether a candidate point covers at least $k$ uncertain points under $\lambda$, and thus complete the feasibility test in $O(n\log M\log n)$ time.

We further observe that $\lambda^*$ is realized by the center of two uncertain points, which lies on the path between their medians. Performing binary search along this path for every pair of uncertain points (via our query data structure) yields a set of candidate values for $\lambda^*$; a final binary search over this candidate set using the feasibility test computes $\lambda^*$. The same framework solves the discrete case with the same time complexity, aided by a tailored coverage-counting data structure.

When $T$ is a path, the feasibility test reduces to the \emph{interval hitting problem}—given $n$ intervals on a line, decide whether some point lies in at least $k$ of them—which runs in $O(n\log n)$ time. To compute $\lambda^*$, we apply parametric search to determine the ascending order (by $x$-coordinate) of the intersections between the curves $y = w_i\Ed(P_i, x)$ and the line $y = \lambda^*$, yielding a faster algorithm for the path version.

\begin{outline}
  Section~\ref{sec:prelimiary} introduces our notation along with several preliminary observations and lemmas. Section~\ref{sec:algorithm} presents our algorithms for the partial one-center problem on trees and the discrete version. In Section~\ref{sec:path}, we develop a faster algorithm for the path case. Finally, Section~\ref{sec:reduction} presents the problem reduction.
\end{outline}


\section{Preliminary}\label{sec:prelimiary}
In this section, we introduce the preprocessing steps and establish several observations and lemmas for the analysis.

An \textit{edge-constrained} case happens when each edge of $T$ contains at least one appearance intervals of uncertain points. For the discrete case, there is a \textit{vertex-constrained} case if every location of uncertain points is at a vertex of $T$ and every vertex of $T$ holds at least one location of of uncertain points (but the center could be in the interior of an edge). In~\cite{ref:WangCo17,ref:WangCo19}, the discrete one-center problem can be reduced into an vertex-constrained instance in $O(|T| +M)$ time. Regarding to our problem, as shown in Section~\ref{sec:reduction}, we can extend the reduction~\cite{ref:WangCo17,ref:WangCo19} to reduce in $O(|T| + M)$ time our problem into an edge-constrained or an vertex-constrained instance accordingly. In the following, we focus on the edge-constrained version for the continuous case and the vertex-constrained version for the discrete case; so $|T| = \theta(M)$ where $M = \sum_{i=1}^{n}m_i$. 

\subsubsection*{The preprocessing work.} 
For each edge, we collect and sort all appearance intervals of uncertain points lying on it, and associate this ordered set with the edge; clearly, these can be done totally in $O(M\log M)$ time. Select an arbitrary vertex of $T$ as its root $r$, compute and store each vertex's distance to the root, and build a lowest common ancestor (LCA) data structure~\cite{ref:BenderTh00,ref:HarelFa84} on $T$ in $O(\vert{}T\vert{})$ time so that the LCA of any two vertices can be queried in $O(1)$ time. Consequently, the distance between any two points on $T$ can be computed in constant time: For each point, identify its adjacent vertex closer to the root in $O(1)$ time; find the LCA of these two vertices in $O(1)$ time; subtract twice the distance between the LCA and the root from the sum of the distances of the two given points to the root. These preprocessing work can be done in $O(M)$ time. 

\subsubsection*{The expected distance.} 
For any interval $I$ on an edge of $T$, denote by $\overline{I}$ its length (the distance of its two endpoints). Given a subtree $T'$ of $T$, let $\mathbb{I}_i(T')$ be the subset of $P_i$'s appearance intervals that are entirely in $T'$. We call $F_i(T') := \sum_{I_{i,j} \in \mathbb{I}_i(T')} f_{i,j}\cdot\overline{I_{i,j}}$ the probability sum of $P_i$ in $T'$. 
For any point $x\in T$, define the distance sum of $P_i$ to $x$ with respect to $T'$ as$$D_i(x, T') = \sum_{I_{i,j} \in \mathbb{I}_i(T')} \int_{I_{i,j}} f_{i,j} \cdot d(x, y)\,dy = \sum_{I_{i,j} \in \mathbb{I}_i(T')} \left( f_{i,j}\overline{I_{i,j}}\cdot \frac{d(x, l_{i,j}) + d(x, r_{i,j})}{2} + \frac{f_{i,j}\overline{I_{i,j}}}{2} - \frac{f_{i,j}(\overline{I_{i,j}})^2}{2} \right).$$

It should be mentioned that the probability of $P_i$ at a single point in one of its appearance interval is zero since integrating $P_i$'s probability density over a single point is zero. 

We define the \emph{complexity} of a continuous piecewise function with $m$ pieces to be $O(m)$. Consider $\Ed(P_i, x)$ of any $P_i \in \mathcal{P}$ as point $x$ moves along any path $\pi$ of $T$. When $T$ is a path, as proved in~\cite{ref:WangOn15}, $\Ed(P_i, x)$ is a unimodal piecewise function that first monotonically decreases and then monotonically increases. 

\begin{lemma}\label{lem:pathdistancefunction}
    \cite{ref:WangOn15} Function $\Ed(P_i,x)$ for $x\in \pi$ is a unimodal piecewise function of complexity $O(m_i)$ and can be explicitly determined in $O(m_i)$ time. 
    More specifically, $\Ed(P_i,x)$ is a parabola (of constant complexity) for $x$ in each appearance interval and is a line segment for $x$ in every other interval. Further, value $\Ed(P_i,q)$ can be compute in $O(\log m_i)$ time for any query point $q$ on the path. 
\end{lemma}

\begin{figure}
    \centering
    \includegraphics[width=0.4\linewidth]{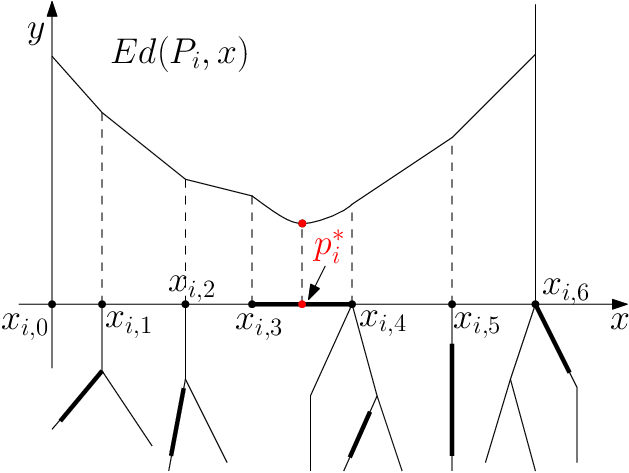}
    \caption{Illustration of the function $\Ed(P_i, x)$ along a path $\pi$ between points $x_0$ and $x_6$ in $T$. Of the six appearance intervals of $P_i$ in $T$, only one lies on $\pi$: the function $\Ed(P_i, x)$ is parabolic on that interval and linear on every other subinterval of $\pi$. Its breakpoints occur at points $x_t$ ($t \in [6]$) that are either endpoints of an appearance interval of $P_i$ or vertices where a subtree hanging off $\pi$ contains an appearance interval of $P_i$. Moreover, $\Ed(P_i, x)$ attains its minimum at the median $p_i^*$ of $P_i$.}
    \label{fig:pathfunction}
\end{figure}

When $T$ is a tree, the behavior of $\Ed(P_i, x)$ along any path $\pi$ of $T$ is more general because $P_i$ may have appearance intervals off $\pi$. Nevertheless, as illustrated in Fig.~\ref{fig:pathfunction}, $\Ed(P_i, x)$ along any path of $T$ exhibits a similar property.

\begin{observation}\label{obs:expecteddistancefunction}
For $x$ along any path $\pi$ in $T$, the function $\Ed(P_i, x)$ is a unimodal piecewise function of complexity $O(m_i)$: it is a parabola (of constant complexity) on each appearance interval of $P_i$ lying on $\pi$, and it is linear on every subpath of $\pi$ that contains no appearance interval of $P_i$ and whose vertices have no incident off-path subtrees containing an appearance interval of $P_i$. Moreover, if $\pi$ contains none of $P_i$'s appearance intervals, then $\Ed(P_i, x)$ is a convex piecewise linear function of complexity $O(m_i)$.
\end{observation}
\begin{proof}
To simplify notation, let $I_1, \dots, I_{m_i}$ denote the appearance intervals of $P_i$, where each $I_j$ spans between endpoints $l_j$ and $r_j$ on $T$, and let $f_1, \dots, f_{m_i}$ be their associated probabilities. Given any path $\pi$ in $T$, let $X_\pi = \{x_0, x_1, \dots, x_N\}$ be an ordered sequence of points in $\pi$ such that $x_0$ and $x_N$ are the two endpoints (vertices) of $\pi$, and every intermediate point $x_j$ is either an endpoint of an appearance interval of $P_i$ lying on $\pi$, or the unique vertex on $\pi$ connecting $\pi$ to an appearance interval of $P_i$ lying outside $\pi$. Clearly, $N = O(m_i)$.

Note that every appearance interval of $P_i$ lying on $\pi$ spans between two consecutive points of $X_\pi$, and that no two appearance intervals on $\pi$ intersect; moreover, any appearance interval outside $\pi$ shares at most one endpoint with $X_\pi$. For each $t \in [N-1]$, if the interval $[x_t, x_{t+1}]$ is an appearance interval of $P_i$, we index it as $I_t$. 
For each appearance interval $I_j$ outside $\pi$, suppose $x_j$ is the unique vertex on $\pi$ connecting $I_j$ to $\pi$. Finally, for every appearance interval $I_j$ of $P_i$, we assume without loss of generality that its endpoint $l_j$ is closer to $x_0$ than $r_j$.

Moreover, for any $t \in [N]$, let $\mathbb{L}^{in}_t$ (resp., $\mathbb{R}^{in}_t$) denote the set of $P_i$'s appearance intervals lying on the subpath of $\pi$ between $x_0$ and $x_t$ (resp., between $x_t$ and $x_N$), and let $\mathbb{L}^{out}_t$ (resp., $\mathbb{R}^{out}_t$) denote the set of $P_i$'s appearance intervals outside $\pi$ that connect to $\pi$ at points between $x_0$ and $x_t$ (resp., between $x_t$ and $x_N$).

Consider $y = \Ed(P_i,x)$ in the $x,y$-coordinate plane where $\pi$ is on the positive side of $x$-axis with $x_0$ at the origin. With a slight abuse of notation, we use $x_j$ (for each $x_j \in X_\pi$) and $x$ to denote both the points on $\pi$ and their corresponding $x$-coordinates. For any $t\in [N-1]$, supposing interval $[x_t, x_{t+1}]$ is an appearance interval of $P_i$, $\Ed(P_i,x)$ for $x\in [x_t, x_{t+1}]$ is: 

\begin{equation*}
\begin{split}
 \Ed(P_i,x) & =  \sum_{j=1}^{m_i}\int_{I_{j}} f_{j}\cdot d(x,z) dz \\
&=  \sum_{I_j\in\mathbb{L}^{in}_t}\int_{x_j}^{x_{j+1}} f_j\cdot (x-z) dz 
+  \sum_{I_s\in\mathbb{L}^{out}_t}\int_{x_s-d(x_s, r_s)}^{x_s - d(x_s, l_s)} f_s\cdot (x-z) dz 
+  \sum_{I_j\in\mathbb{R}^{in}_{t+1}}\int_{x_j}^{x_{j+1}} f_j\cdot (z-x) dz \\
& +  \sum_{I_s\in\mathbb{R}^{out}_{t+1}}\int_{x_s+d(x_s, l_s)}^{x_s + d(x_s, r_s)} f_s\cdot (z-x) dz
+  \int_{x_t}^{x} f_t\cdot (x-z) dz 
+  \int_{x}^{x_{t+1}} f_t\cdot (z-x) dz \\
& = f_tx^2 + x\cdot [\sum_{I_j\in\mathbb{L}^{in}_t\cup\mathbb{L}^{out}_t} f_j\overline{I_j} - f_t(x_t + x_{t+1}) - \sum_{I_j\in\mathbb{R}^{in}_{t+1}\cup\mathbb{R}^{out}_{t+1}} f_j\overline{I_j}] + \sum_{I_j\in\mathbb{L}^{in}_t} f_j\frac{x^2_j-x^2_{j+1}}{2}  + \sum_{I_j\in\mathbb{R}^{in}_{t+1}} f_j\frac{x^2_{j+1}- x^2_j}{2}\\
& +  \sum_{I_s\in\mathbb{L}^{out}_t} - f_sx_s\overline{I_s} + f_s\frac{d^2(x_s, r_s)-d^2(x_s, l_s)}{2} + \sum_{I_s\in\mathbb{R}^{out}_{t+1}} f_sx_s\overline{I_s} + f_s\frac{d^2(x_s, r_s)-d^2(x_s, l_s)}{2}
+ \frac{f_{t}(x^2_{t} + x^2_{t+1})}{2}]
\end{split}
\end{equation*}
 
For each $x_t\in X_{\pi}$, let $a_t$ be the probability of $P_i$'s appearance interval on $\pi$ containing $[x_t, x_{t+1}]$, let $b_{t}$ be $\sum_{I_j\in\mathbb{L}^{in}_t\cup\mathbb{L}^{out}_t} f_j\overline{I_j}-  \sum_{I_j\in\mathbb{R}^{in}_{t+1}\cup\mathbb{R}^{out}_{t+1}} f_j\overline{I_j}$, 
and let $c_{t} $ be $\sum_{I_j\in\mathbb{L}^{in}_t} f_j\frac{x^2_j-x^2_{j+1}}{2}  + \sum_{I_j\in\mathbb{R}^{in}_{t+1}} f_j\frac{x^2_{j+1}- x^2_j}{2} +  \sum_{I_s\in\mathbb{L}^{out}_t} - f_sx_s\overline{I_s} + f_s\frac{d^2(x_s, r_s)-d^2(x_s, l_s)}{2} + \sum_{I_s\in\mathbb{R}^{out}_{t+1}} f_sx_s\overline{I_s} + f_s\frac{d^2(x_s, r_s)-d^2(x_s, l_s)}{2}$. So, we have $\Ed(P_i,x) = a_{t}\cdot x^2 +(b_{t} - f_j(x_{t} + x_{t+1}))\cdot x + c_{t} + \frac{f_{t}(x^2_{t} + x^2_{t+1})}{2}$. Clearly, $\Ed(P_i,x)$ is a parabola for $x\in [x_t, x_{t+1}]$ that opens upward and it reaches the minimum at $x = \frac{b_{t} - f_t(x_{t} + x_{t+1})}{2a_{t}}$. In addition, if $x_{t+1}\leq -\frac{b_{t}- f_j(x_{t} + x_{t+1})}{2a_{t}}$ (resp., $x_t\geq-\frac{b_{t}- f_j(x_{t} + x_{t+1})}{2a_{t}}$, $\Ed(P_i,x)$ monotonically decreases (resp., increases) for $x\in [x_{t},x_{t+1}]$; otherwise, $x_{t}< -\frac{b_{t}- f_j(x_{t} + x_{t+1})}{2a_{t}}<x_{t+1}$ so $\Ed(P_i,x)$ first decreases and then increases as $x$ moves on $[x_{t},x_{t+1}]$. 

Furthermore, suppose $[x_t, x_{t+1}]$ is not an appearance interval of $P_i$.  
We have $\Ed(P_i,x) = b_t\cdot x + c_{t}$ for $x\in [x_t, x_{t+1}]$. 
Note that $\sum_{I_j\in\mathbb{L}^{in}_t\cup\mathbb{L}^{out}_t} f_j\overline{I_j}+  \sum_{I_j\in\mathbb{R}^{in}_{t+1}\cup\mathbb{R}^{out}_{t+1}} f_j\overline{I_j} = 1$. So, if $\sum_{I_j\in\mathbb{L}^{in}_t\cup\mathbb{L}^{out}_t} f_j\overline{I_j}\leq 0.5$ 
then $\Ed(P_i,x)$ monotonically decreases; otherwise, it is larger than $0.5$ 
and consequently, $\Ed(P_i,x)$ monotonically increases. 

Thus, $\Ed(P_i,x)$ is a piecewise function that is a parabola for $x$ in each appearance interval of $P_i$ in $\pi$ and is a line segment for $x$ in any interval $[x_j, x_{j+1}]$ of $\pi$ that is not an appearance interval of $P_i$. The continuity of $\Ed(P_i,x)$ at each $x_t\in X_\pi$ can be verified in a straightforward way so we omit the details. 

We now prove that $\Ed(P_i,x)$ first monotonically decreases and then monotonically 
increases as $x$ moves along $\pi$ from $x_0$ to $x_N$ (that is, $\Ed(P_i,x)$ is a unimodal function). 

Consider any interval $[x_j, x_{j+1}]$ that is an appearance interval of $P_i$. 
Recall that the parabola of $\Ed(P_i,x)$ for $x\in [x_j, x_{j+1}]$ 
achieves its minimum at $x = -\frac{b_j - f_j(x_j + x_{j+1})}{2f_j}$, so 
$\Ed(P_i,x)$ monotonically decreases if $x_{j+1}\leq -\frac{b_j - f_j(x_j + x_{j+1})}{2f_j}$, monotonically increases if $-\frac{b_j - f_j(x_j + x_{j+1})}{2f_j}\leq x_j$, 
and otherwise, $x_j<-\frac{b_j - f_j(x_j + x_{j+1})}{2f_j}<x_{j+1}$ it first increases, 
then decreases and reaches its minimum at $x= -\frac{b_j - f_j(x_j + x_{j+1})}{2f_j}$. 
Solving these inequalities lead: If $\sum_{I_s\in\mathbb{L}^{in}_t\cup\mathbb{L}^{out}_t} f_s\overline{I_s} + f_j\overline{I_j}\leq 0.5$ then $x_{j+1}\leq -\frac{b_j - f_j(x_j + x_{j+1})}{2f_j}$; 
if $\sum_{I_s\in\mathbb{L}^{in}_t\cup\mathbb{L}^{out}_t} f_s\overline{I_s}\geq 0.5$ then $-\frac{b_j - f_j(x_j + x_{j+1})}{2f_j}\leq x_{j}$; 
otherwise, $\sum_{I_s\in\mathbb{L}^{in}_t\cup\mathbb{L}^{out}_t} f_s\overline{I_s}< 0.5$ but $f_j\overline{I_j}+ \sum_{I_s\in\mathbb{L}^{in}_t\cup\mathbb{L}^{out}_t} f_s\overline{I_s}> 0.5$, so $x_j<-\frac{b_j - f_j(x_j + x_{j+1})}{2f_j}<x_{j+1}$. Moreover, for any interval $[x_j, x_{j+1}]$ that is not an appearance interval of $P_i$, if  $\sum_{I_s\in\mathbb{L}^{in}_j\cup\mathbb{L}^{out}_j} f_s\overline{I_s} \leq 0.5$, 
$\Ed(P_i,x)$ monotonically decreases and otherwise, it monotonically increases. 

Observe value $\sum_{I_s\in\mathbb{L}^{in}_j\cup\mathbb{L}^{out}_j} f_s\overline{I_s}$ monotonically increases and changes at each $x_j\in X_\pi$ 
(or $b_j$ monotonically increases and changes at each $x_j\in X_\pi$). 
There is at most one interval on $\pi$, e.g., $[x_t, x_{t+1}]$, such that $\sum_{I_s\in\mathbb{L}^{in}_t\cup\mathbb{L}^{out}_t} f_s\overline{I_s}<0.5$ but $f_t\overline{I_t}+ \sum_{I_s\in\mathbb{L}^{in}_t\cup\mathbb{L}^{out}_t} f_s\overline{I_s}\geq 0.5$. For any interval $[x_j, x_{j+1}]$ with $j<t$, $\Ed(P_i,x)$ is monotonically decreasing, 
but it is monotonically decreasing for $x$ in any interval $[x_j, x_{j+1}]$ with $j>t$; for $x\in [x_t, x_{t+1}]$, $\Ed(P_i,x)$ first increases and then decreases and reaches its minimum 
at $x = -\frac{b_t - f_t(x_t + x_{t+1})}{2f_t}$. 

It should be mentioned that $x = -\frac{b_t - f_t(x_t + x_{t+1})}{2f_t}$ is the unique point on $\pi$ such that $\sum_{I_s\in\mathbb{L}^{in}_t\cup\mathbb{L}^{out}_t} f_s\overline{I_s} + \int_{x_t}^{x_{t+1}}f_tdz=0.5$. 

If no such interval exists, then there must be an interval on $\pi$ that is not an appearance interval of $P_i$, e.g., $[x_j, x_{j+1}]$, such that $\sum_{I_s\in\mathbb{L}^{in}_t\cup\mathbb{L}^{out}_t} f_s\overline{I_s}\leq 0.5$ but $\sum_{I_s\in\mathbb{L}^{in}_{t+1}\cup\mathbb{L}^{out}_{t+1}} f_s\overline{I_s}> 0.5$. 
It is easy to see that $\Ed(P_i,x)$ monotonically increases for $x\in [x_0, x_{j+1}]$ 
while monotonically decreases for $x\in [x_{j+1}, x_N]$; 
$\Ed(P_i,x)$ reaches its unique minimum at $x=x_{j+1}$ (or it reaches the minimum 
at any point of $[x_j,x_{j+1}]$ when $\sum_{I_s\in\mathbb{L}^{in}_t\cup\mathbb{L}^{out}_t} f_s\overline{I_s}=0.5$). 

In a summary, $\Ed(P_i,x)$ for $x$ in any path of $T$ is a unimodal and piecewise function of complexity $O(m_i)$ where each piece on its graph is either a parabolas or line segment.

When $P_i$ has no appearance intervals on $\pi$, for each $j\in [0, N-1]$, 
$\Ed(P_i,x)$ is a line segment for $x\in [x_j, x_{j+1}]$; so 
$\Ed(P_i,x)$ is convex and piecewise linear for $x\in \pi$. \qed
\end{proof}

For any edge $e$ of $T$, removing $e$ but its two vertices from $T$ generates two disjoint subtrees, each called a \emph{hanging} subtree of $e$. By Observation~\ref{obs:expecteddistancefunction}, we have the following result. 

\begin{lemma}\label{lem:edgeexpecteddistance}
For every $i \in [n]$, the function $\Ed(P_i, x)$ for $x \in e$ can be determined in $O(M)$ time; moreover, the value $w_i\Ed(P_i, y)$ at any point $y \in e$ can be computed in $O(\log m_i)$ time.
\end{lemma}
\begin{proof}
Let $e$ be incident to $u$ and $v$, and denote by $T(u,e)$ and $T(v,e)$ the hanging subtrees of $e$ containing $u$ and $v$, respectively. For any index $i \in [n]$, if $P_i$ has no appearance intervals on $e$, then $\Ed(P_i, x)$ on $e(u,v)$ is given by
\[
\bigl[F_i(T(u,e)) - F_i(T(v,e))\bigr] \cdot d(x,u) + D_i(T(u,e), u) + F_i(T(v,e)) \cdot \overline{e(u,v)} + D_i(T(v,e), v).
\]
Otherwise, $P_i$ has $O(m_i)$ appearance intervals on $e$. By Observation~\ref{obs:expecteddistancefunction}, computing this function requires the ordered set of $P_i$'s appearance intervals on $e$ together with the values $F_i(T(u,e))$, $F_i(T(v,e))$, $D_i(T(u,e), u)$, and $D_i(T(v,e), v)$.

We allocate two arrays: an array $A$ whose entry $A[i]$ stores $F_i(T(u,e))$, $F_i(T(v,e))$, $D_i(T(u,e), u)$, and $D_i(T(v,e), v)$, and an array $B$ whose entry $B[i]$ stores the ordered set of $P_i$'s appearance intervals on $e$. Traversing $T(u,e)$ and $T(v,e)$ computes these four values for all $i \in [n]$ in $O(M)$ total time, and scanning the sorted appearance intervals on $e$ extracts the ordered set of appearance intervals for all $P_i$ in $O(M)$ total time. From these data, we can construct the representation of $w_i\Ed(P_i, x)$ on $e$ for all $i \in [n]$ in $O(m_i)$ time each—namely, the ordered set of breakpoints, each paired with its corresponding parabola or line-segment parameters. Consequently, for any query point $y \in e$ and index $i$, the value $w_i\Ed(P_i, y)$ can be evaluated in $O(\log m_i)$ time.
\end{proof}

\subsubsection*{The median of an uncertain point.} 
For each $P_i\in\calP$, the point of $T$ where $\Ed(P_i,x)$ reaches its minimum is called the median of $P_i$. The median of $P_i$ might not be unique and let $p^*_i$ be any of them. Observation~\ref{obs:expecteddistancefunction} implies the following result about locating $p^*_i$.

\begin{corollary}\label{cor:locatemedianforedge}
    For any edge $e(u,v)$, $p^*_i$ is on $e$ if $P_i$'s probability sum in each of its two hanging subtrees is no more than $0.5$, and otherwise, $p^*_i$ is on its hanging subtree 
    where $P_i$'s probability sum is more than $0.5$. 
\end{corollary}

For any vertex $v\in V$, removing $v$ from $T$ generates several disjoint subtrees, 
and each is also called a \emph{split} subtree of $v$. Refer to the subtree induced by the union of $\{v\}$ and any split subtree of $v$ as a \emph{hanging} subtree of $v$. 

By Observation~\ref{obs:expecteddistancefunction} and Corollary~\ref{cor:locatemedianforedge}, we have the following lemma.

\begin{observation}\label{obs:locatemedianforvertex}
    For any vertex $v\in V$, $p^*_i$ is in the hanging subtree of $v$ where $P_i$'s probability sum is more than $0.5$; if $P_i$'s probability sum in each of its hanging subtrees 
    is no more than $0.5$ then $p^*_i$ is at $v$. 
\end{observation}

\subsubsection*{The candidate set of $\lambda^*$.}
For any two uncertain points $P_i$ and $P_j$, by Observation~\ref{obs:expecteddistancefunction}, the center $x^*_{i,j}$ of $P_i$ and $P_j$ must be on the path between their medians $p^*_i$ and $p^*_j$; the center $x^*_{i,j}$ is the projection onto $\pi(p^*_i, p^*_j)$ the lowest point of the upper envelope of the two functions $w_i\Ed(P_i,x)$ and $w_j\Ed(P_j,x)$ for $x\in\pi(p^*_i, p^*_j)$. This lowest point is the unique intersection of the two functions where their slopes have opposite signs; if no such intersection exists, it is the minimum of whichever of $w_i\Ed(P_i,x)$ and $w_j\Ed(P_j,x)$ has the greater minimum.

Recall that our problem seeks a subset $\mathcal{P}_k \subseteq \mathcal{P}$ of size $k$ minimizing $\max_{P_i \in \mathcal{P}_k} \bigl\{ w_i \cdot \Ed(P_i, x) \bigr\}$. For any subset $\mathcal{P}' \subseteq \mathcal{P}$, the point of $T$ that minimizes $\max_{P_i \in \mathcal{P}'} \bigl\{ w_i \cdot \mathrm{Ed}(P_i, x) \bigr\}$ is the center of the uncertain points in $\mathcal{P}'$. Let $\Lambda$ denote the set of the (optimal) one-center objective values over all pairs of uncertain points; clearly, $\vert{}\Lambda\vert{} \le n^2$. Hence, we obtain the following observation.

\begin{observation}\label{obs:candidatesofobjectivevalues}
    $\lambda^*\in \Lambda$. 
\end{observation} 


In the following, for any subtree $T'$ of $T$, let $\mathbb{I}(T')$ denote the subset of all appearance intervals lying in $T'$. For any point $q$ in the $x,y$-plane, denote by $x(q)$ its $x$-coordinate and by $y(q)$ its $y$-coordinate. 

\section{The Algorithm}\label{sec:algorithm}
In this section, we first review the connector-bounded decomposition of a tree~\cite{ref:WangCo19} and introduce the modifications required for our problem in Subsection~\ref{subsec:decomposition}, which underpin our algorithms. Second, Subsection~\ref{subsec:computemedians} presents our method for computing the medians of all uncertain points as a prerequisite for the remaining procedures. Third, Subsection~\ref{subsec:feasibility} gives the feasibility test that decides, for any $\lambda > 0$, whether $\lambda \ge \lambda^*$. Fourth, Subsection~\ref{subsec:optimization} shows how to determine $\lambda^*$. Finally, Subsection~\ref{subsec:discretecase} adapts this framework to the discrete case.

\subsection{The Connector-Bounded Decomposition}\label{subsec:decomposition}
The connector-bounded decomposition of $T$ is a recursive decomposition and constructed as follows. Decompose $T$ at the \emph{centroid} of $T$ into two subtrees; here, the centroid is a node of $T$ such that $T$ can be decomposed into two subtrees which share only the centroid and each of which is of size no more than $\frac{2}{3}$ of $T$'s~\cite{ref:KarivAnC79,ref:MegiddoAn81}. In each resulting subtree, the centroid of $T$ is a \textit{connector} that connects this subtree with the ``outside world''. 
(This common connector vertex is considered to be in only one of the two subtree while it is considered as an open vertex in the other subtree, so $T$ is decomposed into two disjoint subtrees.) Continue to decompose each of the two subtrees at its own centroid; it produces four subtrees in total, each having at most two connectors.

\begin{figure}
    \centering
    \includegraphics[width=0.45\linewidth]{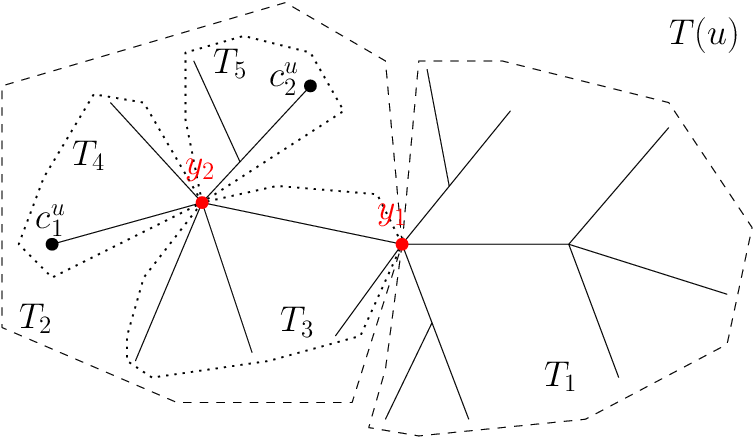}
    \caption{Illustration of decomposing the subtree $T(u)$ in a node $u\in \Gamma$ with two connectors, $c^u_1$ and $c^u_2$. First, $T(u)$ is decomposed at its centroid $y_1$ into two subtrees, $T_1$ and $T_2$ (enclosed by dashed lines), where $T_2$ contains three connectors: $c^u_1$, $c^u_2$, and $y_1$. Second, $T_2$ is decomposed at the centroid $y_2$ of its three connectors into three subtrees, $T_3$, $T_4$, and $T_5$ (enclosed by dashed lines), 
    each containing two connectors.}
    \label{fig:decomposition}
\end{figure}

Observe that decomposing a subtree with two connectors at its centroid produces either two subtrees each with two connectors, or two subtrees having three connectors and one connector, respectively. Because the connector-bounded decomposition restricts every subtree to contain at most two connectors, for each resulting subtree with two connectors, it first decomposes the subtree at its centroid into two subtrees. 
If one of the two resulting subtrees contains three connectors, decomposing that subtree at the centroid of its three connectors generates two or three subtrees each containing exactly two connectors. In short, decomposing a subtree with two connectors contains at most two intermediate centroid-decomposition steps, which decomposes the subtree into two, three, or four subtrees each with at most $\frac{2}{3}$ of its nodes and containing at most two connectors. See fig.~\ref{fig:decomposition}.  

The connector-bounded decomposition recursively decomposes $T$ into $O(1)$ subtrees each with at most two connectors until each resulting subtree is an edge; last, each resulting edge is further decomposed into at most three subtrees: Its non-open connector(s) and an open edge. 

This connector-bounded decomposition on $T$ corresponds a tree $\Gamma$: Its root $\gamma$ stores the whole tree $T$. Each internal node $u$ of $\Gamma$ stores a subtree $T(u)$ of $T$ which contains at most two connectors; $T(u)$ is decomposed into at most four subtrees in the decomposition, and each of them is stored in an (unique) child node of $u$ in $\Gamma$; additionally, $|T(u)| = |T|\cdot (\frac{2}{3})^t$ where $t$ is the depth of $u$ in $\Gamma$. Each leaf node contains either a vertex of $T$ and an open edge of $T$. Given any point $x\in T$, $\Gamma$ has an (unique) leaf where the subtree (the open edge or the vertex) of $T$ contains $x$; the root-to-leaf path to this leaf can be found in $O(\log |T|)$ time. 

\begin{lemma}\label{lem:connectorboundeddecomposition}
 \cite{ref:WangCo19} The height of $\Gamma$ is $O(\log |T|)$ and $\Gamma$ has $O(|T|)$ nodes. The connector-bounded centroid decomposition of $T$ can be computed in $O(|T|\log |T|)$ time.
\end{lemma}

It should be mentioned that for all nodes in the same level of $\Gamma$ (i.e., all nodes with the same depth), all corresponding subtrees of $T$ are pairwise edge-disjoint and their union is $T$; only subtrees belonging to sibling nodes may share a vertex, namely the connector vertex introduced when their parent's subtree was decomposed.

Regarding to our continuous setting, every location of uncertain points is an interval in an edge rather than a single point. We therefore construct the connector-bounded centroid decomposition of $T$ without performing the final step that splits a single edge into an open edge and its incident vertices. As a result, $T$'s subtree in each leaf of $\Gamma$ is a single edge (with at most two connectors), while the subtree corresponding to its parent contains at least two edges. Consequently, for every edge $e$ of $T$, there is a unique node (a leaf) in $\Gamma$ whose subtree is $e$, and the nodes of $\Gamma$ whose subtrees contain $e$ are precisely those on the path from this leaf to the root $\gamma$. 

Note that because every edge of $T$ contains at least one appearance interval, we have $|T(u)|= O(|\mathbb{I}(T(u))|)$ for any node $u$ of $\Gamma$, where $\mathbb{I}(T(u))$ is the set of all appearance intervals in $T(u)$. However, for all nodes in the same level of $\Gamma$, the corresponding sets $\mathbb{I}(T(u))$ are disjoint and their union is $\mathbb{I}(T)$. 

Furthermore, for each node $u$ of $\Gamma$, let $c^u_1$ and $c^u_2$ denote the two connectors of $T(u)$. If $T(u)$ has only one connector, we set $c^u_2$ to be an arbitrary leaf vertex of $T(u)$; for the root $\gamma$, we choose the two connectors of $T(\gamma)$ to be any two distinct leaf vertices of $T$. Denote by $T(u,c^u_1)$ (resp., $T(u,c^u_2)$) the subtree connected to $T(u)$ via $c^u_1$ (resp., $c^u_2$), so that $T(u)$, $T(u,c^u_1)$, and $T(u,c^u_2)$ are pairwise edge-disjoint and satisfy $T(u) \cup T(u,c^u_1) \cup T(u,c^u_2) = T$. In addition, for each node $u$ of $\Gamma$, we designate $c^u_1$ as the root of $T(u)$ and build a lowest common ancestor data structure~\cite{ref:BenderTh00,ref:HarelFa84} on $T(u)$, allowing us to determine whether a point lies on the path between $c^u_1$ and $c^u_2$. Constructing $\Gamma$ together with these auxiliary structures takes $O(M\log M)$ time in total.

\subsection{Computing Medians}\label{subsec:computemedians}
Consider the connector-bounded decomposition of $T$. For each node $u$ of $\Gamma$, let $L(u)$ denote the ordered \emph{index list} of uncertain points whose medians lie in $T(u)$ excluding its two connectors; hence, the sets $L(u)$ across all nodes at the same level of $\Gamma$ are pairwise disjoint. Let $L(u,c^u_1)$ be a copy of $L(u)$ in which each index $i \in L(u,c^u_1)$ is augmented with $P_i$'s probability sum $F_i(T(u,c^u_1))$ in $T(u,c^u_1)$, and its distance sum $D_i(c^u_1, T(u,c^u_1))$ to $c^u_1$ w.r.t. $T(u,c^u_1)$. Analogously, let $L(u,c^u_2)$ be a copy of $L(u)$ in which each index $i \in L(u,c^u_2)$ is augmented with $F_i(T(u,c^u_2))$ and $D_i(c^u_2, T(u,c^u_2))$. We refer to $L(u)$, $L(u,c^u_1)$ and $L(u,c^u_2)$ as the \emph{information lists} of $u$.

In the discrete version, the median of each $P_i$ lies at a vertex of $T$ and 
all medians can be found in $O(M\log M)$ time~\cite{ref:WangCo19}: The algorithm of~\cite{ref:WangCo19} processes the nodes of $\Gamma$ (and their corresponding subtrees of $T$) in a top-down manner to compute the information lists $L(u)$, $L(u,c^u_1)$, and $L(u,c^u_2)$ for every $u \in \Gamma$ while simultaneously locating all medians. Specifically, for each node $u\in \Gamma$, the algorithm computes the information list for its child nodes while finding for uncertain points with index in $L(u)$ the medians that are at the $O(1)$ vertices where $T(u)$ is decomposed. Last, for each leaf $\mu \in \Gamma$ whose subtree $T(\mu)$ is a single vertex, if $L(\mu) \neq \emptyset$ (which occurs when some uncertain point has a location at vertex $T(\mu)$ with the probability greater than $0.5$), by Observation~\ref{obs:locatemedianforvertex}, the median $p^*_i$ for each $i \in L(\mu)$ is at vertex $T(\mu)$. 

In the continuous setting, however, the median of each $P_i$ may lie in the interior of an edge, so the approach for the discrete version cannot be applied directly. Nevertheless, Observation~\ref{obs:locatemedianforvertex} and Corollary~\ref{cor:locatemedianforedge} allow us to generalize the above approach for the continuous setting to find all medians in the same time complexity.


\begin{lemma}\label{lem:computingmedians}
    Medians $p^*_i$ for all $i\in [n]$ can be found in $O(M\log M)$ time. 
\end{lemma}
\begin{proof}
Consider the connector-bounded decomposition of $T$ for the continuous setting. For the root $\gamma$, we insert in order all indices between $1$ and $n$ into $L(\gamma)$. Iterative over $L(\gamma)$ while appending for each index $i\in L(\gamma)$ the triple $(i, F_i(T(\gamma,c^\gamma_1))=0, D_i(c^\gamma_1, T(\gamma,c^\gamma_1))=0)$ to $L(\gamma,c^\gamma_1)$, and the triple $(i, F_i(T(\gamma,c^\gamma_2))=0, D_i(c^\gamma_2, T(\gamma,c^\gamma_2))=0)$ to $L(\gamma,c^\gamma_2)$. 

Next, we process the internal nodes of $\Gamma$ in a top-down manner: For each internal node $u \in \Gamma$, we compute the information lists of its children while identifying all medians located at the $O(1)$ vertices of $T(u)$ where $T(u)$ is decomposed. Throughout the procedure, we maintain two arrays $F[1 \dots n]$ and $D[1 \dots n]$, both initialized to zero, to compute the probability sums and distance sums.

Consider any internal node $u$ of $\Gamma$. The information lists for $u$ have been computed, and it has at most four child nodes. According to the decomposition, $T(u)$ is decomposed into two subtrees each with at most two connectors, or the decomposition of $T(u)$ contains two intermediate centroid-decomposition steps: First, it is decomposed into two subtrees one of which contains exactly one connector (the centroid of $T(u)$) but the other contains three connectors; further, the one with three connectors is decomposed at the centroid of its three connectors into two or three subtrees each with exactly two connectors. 

We first discuss the situation where the decomposition of $T(u)$ consists of one intermediate centroid-decomposition step: $T(u)$ is decomposed at its centroid $c$ 
into two subtrees with two connectors. Let $u_1$ and $u_2$ be the two child nodes of $u$. 
$y$ is the common connector of $T(u_1)$ and $T(u_2)$, and suppose $c^{u_1}_1 = c^{u_2}_1 = y$; so $c^{u_1}_2$ and $c^{u_2}_2$ are the two connectors from $T(u)$.  

Reset $F[i] = 0$ and $D[i] = 0$ for each $i\in L(u)$. We then compute $F_i(T(u_1)\cup T(u_1, c^{u_1}_2))$ for each index $i\in L(u)$ to find $L(u_1)$ and $L(u_2)$. In details, we add $f_{i,j}\overline{I_{i,j}}$ to $F[i]$ for each appearance interval $I_{i,j}$ in $T(u_1)$; for the connector $c^{u_1}_2$ of $T(u_1)$, due to $T(u, c^{u_1}_2) = T(u_1, c^{u_1}_2)$, we iterate over $L(u, c^{u_1}_2)$ to add $F_i(T(u, c^{u_1}_2))$ to $F[i]$ for each $i\in L(u, c^{u_1}_2)$. Last, we check $F[i]$ for each $i\in L(u)$ in order: By Observation~\ref{obs:locatemedianforvertex}, if $F[i] = 0.5$ then $p^*_i$ is at $y$; if $F[i]>0.5$ then we append $i$ to $L(u_1)$; otherwise, $F[i]<0.5$ and we append $i$ to $L(u_2)$. Clearly, the running time is $O(|L(u)| + |\mathbb{I}(T(u))|)$, which is $O(|\mathbb{I}(T(u))|)$ due to $|L(u)|\leq |\mathbb{I}(T(u))|$. 

To compute $L(u_1, c^{u_1}_1)$ where $c^{u_1}_1= y$, it suffices to compute for each $i\in L(u_1)$, value $F_i(T(u_1, c^{u_1}_1))$ and $D_i(c^{u_1}_1,T(u_1, c^{u_1}_1))$, where $T(u_1, c^{u_1}_1)$ is exactly $T(u_2)\cup T(u_2, c^{u_2}_2)$. 
First, reset $F[i]= 0$ and $D[i] = 0$ for each $i\in L(u)$. Second, for each appearance interval $I_{i,j}$ in $T(u_2)$, we add $f_{i,j}\overline{I_{i,j}}$ to $F[i]$ and value $f_{i,j}\overline{I_{i,j}}\cdot\frac{d(l_{i,j},y)+d(r_{i,j},y)}{2} +\frac{f_{i,j}\overline{I_{i,j}}}{2}-\frac{f_{i,j}(\overline{I_{i,j}})^2}{2}$ to $D[i]$. For the connector $c^{u_2}_2$ of $T(u_2)$, due to $T(u, c^{u_2}_2) = T(u_2, c^{u_2}_2)$, we iterate over $L(u, c^{u_2}_2)$: For each $i\in L(u, c^{u_2}_2)$, add value $F_i(T(u, c^{u_2}_2))$ to $F[i]$, and add to $D[i]$ $P_i$'s distance sum to $c^{u_1}_1$ w.r.t. $T(u, c^{u_2}_2)$, which is the sum of $D_i(c^{u_2}_2, T(u,c^{u_2}_2))$ and $d(c^{u_2}_2, y)\cdot F_i(T(u, c^{u_2}_2))$. 
Last, we scan $L(u_1)$ while appending the triple $(i, F[i], D[i])$ to $L(u_1, c^{u_1}_1)$ for each $i\in L(u_1)$. All these computation can be done in $O(|\mathbb{I}(T(u))|)$ time.  

Regarding to $L(u_1, c^{u_1}_2)$ for $u_1$, since $c^{u_1}_2$ is the common connector of $T(u)$ and $T(u_1)$, $L(u_1, c^{u_1}_2)$ is a subsequence of $L(u, c^{u_1}_2)$. Because both $L(u_1)$ and $L(u, c^{u_1}_2)$ are sorted by the indices, $L(u_1, c^{u_1}_2)$ can be computed by merging two sorted list $L(u_1)$ and $L(u, c^{u_1}_2)$ in $O(|\mathbb{I}(T(u))|)$ time. 

It follows that the information list for $T(u_1)$ can be obtained in $O(|\mathbb{I}(T(u))|)$ time. It is clear to see that the information lists for $u_2$ can be computed similarly in $O(|\mathbb{I}(T(u))|)$ time; we omit the details. As a result, we spend $O(|\mathbb{I}(T(u))|)$ time on computing the information lists for the two child nodes of $u$. 

In the other situation, $u$ has more than two child nodes since the procedure of decomposing $T(u)$ consists of two intermediate centroid-decomposition steps. It is quite clear that we can adapt the above algorithm for the \emph{two-children} case to compute the information lists of the two intermediate subtrees generated after the first centroid-decomposition step, and then adapt it again to the intermediate subtree with three connectors to find the information lists of each resulting subtree obtained by decomposing the intermediate subtree at the centroid of its three connectors. The running time is $O(|\mathbb{I}(T(u))|)$.  

Process every internal node $u$ as the above described in $O(|\mathbb{I}(T(u))|)$ time. It follows that the information lists for all nodes, together with all medians located at the decomposition vertices of $T$, can be computed in $O(M\log M)$ time. 

Finally, we process each leaf node $\mu$ of $\Gamma$ to find, for every index $i \in L(\mu)$, the median of $P_i$ on the edge $T(\mu)$. Throughout the procedure, we maintain an array $A[1 \dots n]$ where $A[i]$ stores the ordered list of $P_i$'s appearance intervals lying on the edge in the node currently being processed. Recall that each edge of $T$ is associated with the ordered list of all appearance intervals on it (sorted by their endpoints closer to an incident vertex of the edge). For each leaf $\mu$, we iterate over its associated list of appearance intervals and append each interval $I_{i,j}$ to the end of $A[i]$; upon completion, $A[i]$ holds the sorted list of $P_i$'s appearance intervals on edge $T(\mu)$. 
We then process $A[i]$ for each $i \in L(\mu)$ to determine the function $\Ed(P_i, x)$ for $x \in T(\mu)$ and its median $p^*_i$. As shown in Lemma~\ref{lem:edgeexpecteddistance}, given $F_i(T(\mu, c^{\mu}_1))$, $F_i(T(\mu, c^{\mu}_2))$, $D_i(c^{\mu}_1, T(\mu, c^{\mu}_1))$, and $D_i(c^{\mu}_2, T(\mu, c^{\mu}_2))$, both $w_i\Ed(P_i, x)$ on $T(\mu)$ and $p^*_i$ can be computed in the time linear to the number of $P_i$'s appearance intervals on $T(\mu)$. Last, we reset $A[i]$ to the empty list for each index $i \in L(\mu)$. Hence, finding all medians on the edge $T(\mu)$ takes $O(\mathbb{I}(T(\mu)))$ time, and processing all leaf nodes of $\Gamma$ takes $O(M)$ time in total.

Putting together the processing of all internal and leaf nodes of $\Gamma$, all medians of the uncertain points can be found in $O(M\log M)$ time. \qed  
\end{proof}

\subsection{The Feasibility Test}\label{subsec:feasibility}
We say that an uncertain point is covered by a point $q$ of $T$ (under $\lambda$) iff $w_i\Ed(P_i,q)\leq\lambda$. Given any $\lambda>0$, the goal is to determine whether there is a point on $T$ that covers $k$ uncertain points. If yes, $\lambda\geq\lambda^*$ and so $\lambda$ is feasible; otherwise, $\lambda<\lambda^*$ and it is infeasible. To determine the feasibility of $\lambda$, we shall identify a candidate set of $O(n)$ points on $T$ such that $\lambda \geq \lambda^*$ implies at least one point in the set covers $k$ uncertain points.

Recall that $r$ is the root of $T$; $\Ed(P_i,x)$ of each $P_i\in\calP$ monotonically increases as $x$ moves away from $p^*_i$. So, if $w_i\Ed(P_i,p^*_i)\leq\lambda$ then there is an (unique) point in $\pi(p^*_i, r)$ that is closest to $r$ and covers $P_i$ under $\lambda$; if $w_i\Ed(P_i,p^*_i)>\lambda$, no such points exist since $P_i$ can not be covered by any point of $T$. For each $P_i\in\calP$ with $w_i\Ed(P_i,p^*_i)\leq\lambda$, denote by $x^\lambda_i$ that highest point in $\pi(p^*_i, r)$ covering $P_i$. Let $Q^\lambda$ be the set of points $x^\lambda_i$ for all $P_i\in\calP$ with $w_i\Ed(P_i,p^*_i)\leq\lambda$; in addition, if $r\notin Q^\lambda$, append $r$ to $Q^\lambda$. We have the following observation. 

\begin{observation}\label{obs:centerset}
    If $\lambda\geq\lambda^*$ then at least one point of $Q^\lambda$ covers $k$ uncertain points in $\calP$.  
\end{observation}
\begin{proof}
    Suppose each point of $Q^\lambda$ covers less than $k$ uncertain points. 
    Due to $\lambda\geq\lambda^*$, 
    there is a point in $T$ but not in $Q^\lambda$ that covers $k$ uncertain points; 
    let $q$ denote this vertex of $T$. 
    Consider the closest point of $Q^\lambda$ to $q$ in path $\pi(q, r)$. 
    We shall show below this point also covers at least $k$ uncertain points.  

    First, we claim that $Q^\lambda$ contains at least one point in $\pi(q, r)$. 
    Consider any uncertain point $P_j$ covered by $q$. If either $\pi(q, r)$ is a subpath of $\pi(p^*_j, r)$ or $\pi(p^*_j, r)$ is a subpath of $\pi(q, r)$, 
    then $x^\lambda_j$ is in $\pi(q, r)$ due to $w_j\Ed(P_j,q)\leq\lambda$. 
    Otherwise, let $c$ be the lowest common ancestor of $q$ and $p^*_j$. Due to $w_j\Ed(P_j,q)\leq\lambda$, $w_j\Ed(P_j,x)\leq\lambda$ for any $x\in\pi(q,c)\cup\pi(p^*_j,c)$; this implies that $x^\lambda_j\in \pi(c,r)$. 
    Hence, the claim is true. 

    Let $x'$ be the point of $Q^\lambda$ closest to $q$ in path $\pi(q, r)$. 
    For each uncertain point $P_i$ covered by $q$, if either $\pi(q, r)$ or $\pi(p^*_j, r)$ is a subpath of the other, then $w_i\Ed(P_i,x')\leq\lambda$ due to $w_i\Ed(P_i,q)\leq\lambda$ and $x^\lambda_i\in\pi(x', r)$. Otherwise, $x^\lambda_i$ is on the path between $r$ and the lowest common ancestor of $q$ and $p^*_i$, which implies $w_i\Ed(P_i,x')\leq\lambda$. It follows that $x'$ covers each uncertain point covered by $q$, so the observation holds. \qed
\end{proof}

Observation~\ref{obs:centerset} yields the following two-step framework for deciding the feasibility of $\lambda$: First, compute $Q^\lambda$. Second, iterate over $Q^\lambda$ to count for each point how many uncertain points it covers, terminating immediately upon encountering a point that covers at least $k$ uncertain points. If no point of $Q^\lambda$ covers $k$ uncertain points, $\lambda$ is infeasible. 

As we shall show in the below, after computing all medians and constructing a data structure in $O(M\log M)$ time, $Q^\lambda$ can be computed in $O(M +n\log^2 M)$ time, and the second step runs in $O(M\log M\log n)$ time. Thus, after $O(M\log M)$ preprocessing, the feasibility of $\lambda$ can be determined in $O(M\log M\log n + n\log^2 M)$. 

\begin{lemma}\label{lem:feasibilitytest}
    For any given $\lambda$, with $O(M\log M)$ preprocessing work, we can determine whether $\lambda\geq\lambda^*$ in $O(M\log M\log n + n\log^2 M)$ time.  
\end{lemma}

\subsubsection*{The first step.}
For each $i\in [n]$, $x^\lambda_i$ can be computed by performing a binary search on path $\pi(p^*_i, r)$: For each examined vertex $v$ of $\pi(p^*_i, r)$, we first perform a \emph{expected-distance} query to compute $w_i\Ed(P_i,v)$; if $w_i\Ed(P_i,v)\leq \lambda$ then $x^\lambda_i$ is in path $\pi(v, r)$ and otherwise, it is in $\pi(p^*_i, v)$. 
The edge of $\pi(p^*_i, r)$ that contains $x^\lambda_i$ can be obtained after examining $O(\log M)$ vertices of $\pi(p^*_i, r)$. Next, we perform an \emph{edge-function} query to determine function $w_i\Ed(P_i,x)$ for $x$ in this edge, and then solve $w_i\Ed(P_i,x) =\lambda$ 
to compute $x^\lambda_i$ in $O(\log m_i)$ time. In terms of efficiency, given the path $\pi(p^*_i, r)$, computing $x^\lambda_i$ is dominated by $O(\log M)$ expected-distance queries and $O(1)$ edge-function queries.

The expected-distance query is defined as follows: Given any point $y\in T$ and any index $i\in [n]$, the goal is to compute $w_i\Ed(P_i,y)$. The edge-function query is: Given any edge $e$ of $T$ and any index $i\in [n]$, the goal is to determine function $w_i\Ed(P_i,x)$ for $x\in e$. To accelerate both operations, we develop a data structure supporting both queries. Note that for edge-function queries, the data structure stores the parameters of the candidate functions, so the query simply retrieves the parameter entry for the requested function rather than reporting the function explicitly.

\begin{lemma}\label{lem:distancequerydatastructure}
    One can build a data structure in $O(M\log M)$ time that answers the edge-function query and the expected-distance query respectively in $O(\log M)$ time.  
\end{lemma}
\begin{proof}
    Consider the connector-bounded decomposition of $T$ (for the continuous setting). For any node $u\in\Gamma$, define the six information lists (sets) $H(u)$, $H(u,c^u_1)$, $H(u,c^u_2)$, $Y(u)$, $Y(u,c^u_1)$ and $Y(u,c^u_2)$ as follows. 
    $H(u)$ is the ordered index set of all uncertain points that have an appearance interval in $T(u)$, $H(u,c^u_1)$ (resp., $H(u,c^u_2)$) is a copy of $H(u)$ in which each index $i$ is augmented is attached with $P_i$'s probability sum in subtree $T(u,c^u_1)$ (resp., $T(u,c^u_2)$) and $P_i$'s distance sum to $c^u_1$ w.r.t. $T(u,c^u_1)$ (resp., to $c^u_2$ w.r.t. $T(u,c^u_2)$). $Y(u)$ is the ordered index set of all uncertain points which have no appearance intervals in $T(u)$ but have at least one in the subtree of $u$'s parent node.  $Y(u,c^u_1)$ (resp., $Y(u,c^u_2)$) is a copy of $Y(u)$ in which each index $i$ is augmented with $P_i$'s probability sum in $T(u,c^u_1)$ (resp., $T(u,c^u_2)$) and $P_i$'s distance sum to $c^u_1$ w.r.t. $T(u,c^u_1)$ (resp., to $c^u_2$ w.r.t. $T(u,c^u_2)$). 
    For each leaf node $\mu\in\Gamma$, there is an additional list (set) $S(\mu)$: 
    $S(\mu)$ is a copy of $H(\mu)$ where each index $i$ is attached with the representation 
    of function $w_i\Ed(P_i,x)$ for $x$ in edge $T(\mu)$—namely, the ordered set of its $O(m_i)$ breakpoints, each paired with its corresponding parabola or line-segment coefficients. 

    By definition, along any leaf-to-root path of $\Gamma$, the sets $Y(u)$ are pairwise disjoint, and their union equals $H(\gamma) \setminus H(v)$, where $v$ denotes the leaf node. Moreover, for each edge of $T$, all nodes of $\Gamma$ whose subtrees containing this edge form a leaf-to-root path of $\Gamma$. To answer an edge-function query, it suffices to solve two subproblems: for each node $u$ of $\Gamma$, determining the function $w_i\Ed(P_i, x)$ with $i \in Y(u)$ for $x$ on any given edge of $T(u)$; and for each leaf node $\mu$, determining the function $w_i\Ed(P_i, x)$ with $i \in H(\mu)$ for $x$ on the edge $T(\mu)$. An expected-distance query can then be answered directly from the result of an edge-function query.

    \begin{itemize}
        \item Consider the edge-function query for any node $u$ of $\Gamma$ w.r.t. $Y(u)$.  Suppose the information lists for $u$ have been computed. Given any edge $e(v_1,v_2)$ of $T(u)$ and any index $i\in Y(u)$, the goal is to determine function $w_i\Ed(P_i,x)$ for $x\in e$, which is a linear function. First, determine whether $e(v_1, v_2)$ lies on the path $\pi(c^u_1, c^u_2)$ in $O(1)$ time: Find the one of $v_1$ and $v_2$ that is closer to $c^u_1$ in constant time. Without loss of generality, suppose $v_1$ is closer to $c^u_1$ than $v_2$. $e(v_1, v_2)$ is in path $\pi(c^u_1, c^u_2)$ iff $d(v_1, c^u_1) + d(v_2, c^u_2) +\overline{e(v_1,v_2)} = d(c^u_1, c^u_2)$, which can be checked in $O(1)$ time. When $e(v_1, v_2) \subseteq \pi(c^u_1, c^u_2)$, Lemma~\ref{lem:edgeexpecteddistance} gives $\Ed(P_i, x) = \bigl[F_i(T(u, c^u_1)) - F_i(T(u, c^u_2))\bigr]\cdot d(x, v_1) + F_i(T(u, c^u_1))\cdot d(c^u_1, v_1) + D_i(c^u_1, T(u, c^u_1)) + F_i(T(u, c^u_2))\cdot d(c^u_2, v_1) + D_i(c^u_2, T(u, c^u_2)) $ for $x \in e(v_1, v_2)$. By performing a binary search respectively on $L(u, c^u_1)$ and $L(u, c^u_2)$ to find values $F_i(T(u, c^u_1)), F_i(T(u, c^u_2)), D_i(c^u_1, T(u, c^u_1))$, and $ D_i(c^u_2, T(u, c^u_2))$, $w_i\Ed(P_i, x)$ for $x\in e(v_1, v_2)$ can be known in $O(\log n)$ time.
        
        When $e(v_1, v_2) \not\subseteq \pi(c^u_1, c^u_2)$, function $\Ed(P_i, x)$ for $x\in e(v_1, v_2)$ is given by $d(x, v_1) + F_i(T(u, c^u_1))\cdot d(c^u_1, v_1) + D_i(c^u_1, T(u, c^u_1)) + F_i(T(u, c^u_2))\cdot d(c^u_2, v_1) + D_i(c^u_2, T(u, c^u_2))$ which can be determined in $O(\log n)$ time. For each case, store the function representation in an array and return only the corresponding array entry. Hence, for any node $u$ of $\Gamma$, given the information list of $u$, the edge-function query on any given $i\in Y(u)$ and an edge in $T(u)$ takes $O(\log n)$ time.

        \item Consider the edge-function query for any given leaf $\mu$ of $\Gamma$: 
        Given any index $i \in H(\mu)$, the goal is to determine $w_i\Ed(P_i, x)$ for $x$ on the edge $T(\mu)$. Given list $S(\mu)$, locating the entry for function $w_i\Ed(P_i, x)$ on $T(\mu)$ via a binary search over $S(\mu)$ takes $O(\log n)$ time, 
        whereas reporting the full function requires $O(\log n + m_i)$ time. 
    \end{itemize}
    
    All of the above queries rely on the information lists of the nodes of $\Gamma$, which are computed as follows.
    
    In the first phase, we process all nodes of $\Gamma$ in a top-down manner to compute lists $H(u)$, $H(u,c^u_1)$, $H(u,c^u_2)$, $Y(u)$, $Y(u,c^u_1)$ and $Y(u,c^u_2)$ for each node $u\in\Gamma$ to support the query with any given $i\in Y(u)$ and any edge in $T(u)$. Two arrays $F[1\cdots n]$ and $D[1\cdots n]$ will be used to compute the probability sums and the distance sums through the procedure. 

    For the root $\gamma$, we append each index $i \in [n]$ in order to $H(\gamma)$, and the triple $(i, 0, 0)$ to both $H(\gamma, c^\gamma_1)$ and $H(\gamma, c^\gamma_2)$. The lists $Y(\gamma)$, $Y(\gamma, c^\gamma_1)$, and $Y(\gamma, c^\gamma_2)$ are initialized as empty. We then process all internal nodes of $\Gamma$ in a top-down manner, computing these six information lists for the children of each internal node $u$. 
    
    Consider any internal node of $u$ with two child nodes $u_1$ and $u_2$. Let $c$ be the centroid of $T(u)$ and suppose $c^{u_1}_1 = c^{u_2}_1 = c$. By definition, we have $H(u_1)\cup H(u_2) = H(u)$, $Y(u_1)\cup Y(u_2) \subset H(u)$, $Y(u_1)\cap Y(u_2) = \emptyset$, and $H(u)\leq \mathbb{I}(T(u))$. The information lists have been computed for $u$, and we are about to compute the information lists for $u_1$ and $u_2$. First, iterative over $H(u)$ to reset $F[i]= 0$ and $D[i]= 0$ for each index $i\in H(u)$. Then, for each appearance interval $I_{i,j}$ in $T(u_1)$, add $f_{i,j}\cdot\overline{I_{i,j}}$ to $F[i]$. 
    Next, we iterative over $H(u)$ to check $F[i]$ for each $i\in H(u)$ in order: 
    If $F[i] = 0$ then we append $i$ to $Y(u_1)$, and otherwise, $F[i] > 0$ so we append $i$ to $H(u_1)$. The running time is $O(|\mathbb{I}(T(u))|)$. 
    
    With $H(u_1)$ and $Y(u_1)$, the other information lists of $u_1$ can be computed as follows. 
    First, iterative over $H(u)$ to reset $F[i]= 0$ and $D[i]= 0$ for each $i\in H(u)$. Since $T(u_1, c^{u_1}_1=c)$ is exact $T(u_2)\cup T(u_2, c^u_2)$, we then traverse $T(u_2)\cup T(u_2, c^u_2)$ to compute $H(u_1,c^{u_1}_1)$ and $Y(u_1,c^{u_1}_1)$. 
    In details, for each appearance interval $I_{i,j}$ in $T(u_2)$, add value $f_{i,j}\cdot\overline{I_{i,j}}$ to $F[i]$ and value $f_{i,j}\cdot\overline{I_{i,j}}\frac{d(l_{i,j},c)+d(r_{i,j},c)}{2} +\frac{f_{i,j}\overline{I_{i,j}}}{2}-\frac{f_{i,j}(\overline{I_{i,j}})^2}{2}$ to $D[i]$. Next, due to $T(u_2, c^{u_2}_2) = T(u, c^{u_2}_2)$, we iterate over list $L(u, c^{u_2}_2)$: For each $i\in L(u, c^{u_2}_2)$, add value $F_i(T(u, c^{u_2}_2))$ to $F[i]$, 
    and add to $D[i]$ the sum of $D_i(c^{u_2}_2, T(u,c^{u_2}_2))$ and 
    $d(c^{u_2}_2, c)\cdot F_i(T(u, c^{u_2}_2))$, which is $P_i$'s distance sum to $c^{u_1}_1$ w.r.t. $T(u_2, c^{u_2}_2)$. Last, we scan $H(u_1)$ (resp., $Y(u_1)$) to add the triple $(i, F[i], D[i])$ for each $i\in H(u_1)$ (resp., $i\in Y(u_1)$) to $L(u_1,c^u_1)$ (resp., $Y(u_1,c^u_1)$). Moreover, $H(u_1, c^{u_1}_2)$ (resp., $Y(u_1, c^{u_1}_2)$) can be computed by merging two sorted lists $H(u_1)$ and $H(u,c^{u_1}_2)$ (resp., merging $Y(u_1)$ and $H(u,c^{u_1}_2)$) due to $T(u_1, c^{u_1}_2) = T(u, c^{u_1}_2)$. Clearly, we spend $O(|\mathbb{I}(T(u))|)$ time on computing the six information lists for $u_1$. The information lists for $u_2$ can be computed similarly in $O(|\mathbb{I}(T(u))|)$ time. 

    For any internal node $u$ of $\Gamma$ with three or four child nodes, 
    since the procedure of decomposing $T(u)$ contains two intermediate centroid-decomposition steps, we can adapt the above two-children algorithm to find the information lists for all child nodes in $O(|\mathbb{I}(T(u))|)$ time. 
    
    It thus follows that lists $H(u)$, $H(u,c^u_1)$, $H(u,c^u_2)$, $Y(u)$, $Y(u,c^u_1)$ and $Y(u,c^u_2)$ for all nodes of $\Gamma$ can be computed in $O(M\log M)$ time; 
    the total size of sets $H(u)$ for all nodes of $\Gamma$ is $O(M\log M)$ and 
    so is the total size of sets $Y(u)$. 

    In the second phase, we determine list $S(\mu)$ for each leaf $\mu$ of $\Gamma$. As in Lemma~\ref{lem:computingmedians}, we process each leaf $\mu$ to determine, for each index $i \in H(\mu)$, the function $w_i\Ed(P_i, x)$ for $x$ on the edge $T(\mu)$ in the time 
    linear to the number of $P_i$'s appearance intervals lying in $T(\mu)$. Note that for each leaf node $\mu$ and each index $i \in H(\mu)$, once $w_i\Ed(P_i, x)$ on $T(\mu)$ is determined, we associate with index $i$ its representation on $T(\mu)$—namely, the ordered set of its breakpoints, each paired with its corresponding parabola or line-segment coefficients—and store it in $S(\mu)$. Since the total size of set $S(\mu)$ of all leaf nodes is $O(M)$, the second phase runs in $O(M)$ time. 

    Furthermore, we perform additional preprocessing to support queries across the entire tree $\Gamma$. We construct a fractional cascading structure~\cite{ref:ChazelleFr86} on all ordered lists $H(u)$ for all nodes $u$ of $\Gamma$, which can be done in the time linear to the total size of all lists $H(u)$. With the fractional cascading structure, for any given index $i$ and any leaf-to-root path of $\gamma$, the last (lowest) node of the path whose list $H(u)$ contains index $i$ can be found in $O(\log M)$ time as follows: Perform a binary search on $H(\gamma)$ to find index $i$ and then spend a constant time on each subsequent node $u$ of the path to find index $i$ in list $H(u)$. 

    We are now ready to describe how each query is answered on $\Gamma$. 
    Consider the edge-function query for any given edge $e(v_1, v_2)$ and index $i$. 
    First, find in $O(\log M)$ time the path from $\gamma$ to the leaf whose subtree of $T$ is $e(v_1, v_2)$. Then, find in $O(\log M)$ time the last node $u'$ on the path whose set $H(u')$ contains index $i$. If $u'$ is not a leaf then index $i$ belongs to set $Y(u)$ of one of its child nodes, and this child node can be identified in $O(\log M)$ time; 
    then the entry for function $w_i\Ed(P_i, x)$ on $e(v_1, v_2)$ can be obtained as the above described in $O(\log n)$ time. Otherwise, $u'$ is a leaf and we determine in $O(\log M)$ time which of $H(u')$ and $Y(u')$ contains index $i$. For either case, following the procedure above yields the entry of function $w_i\Ed(P_i,x)$ in $x\in e(v_1, v_2)$ in $O(\log n)$ time. 

    It thus follows that the edge-function query can be answered in $O(\log M)$ time. For the expected-distance query, we first perform an edge-function query for the given index $i$ and the edge containing the given point $x$, and then compute value $w_i\Ed(P_i,x)$ in $O(\log m_i)$ time. 
    
    Overall, with $O(M\log M)$ preprocessing, the edge-function query and the expected-distance query can be answered in $O(\log M)$ time.\qed
\end{proof}

We are now ready to present the complete procedure for computing $Q^\lambda$. As preprocessing, we compute the medians of all uncertain points via Lemma~\ref{lem:computingmedians} and associate each edge of $T$ with the set of all medians lying on it, taking $O(M\log M)$ time in total. We then apply Lemma~\ref{lem:distancequerydatastructure} to construct the data structure in $O(M\log M)$ time.

Recall that $x^\lambda_i$ for each $i\in [n]$ can be computed by performing a binary search on the path $\pi(p^*_i, r)$. To compute $Q^\lambda$, instead of enumerating the path $\pi(p^*_i, r)$ for each $i\in [n]$ individually, we shall perform a post-order traversal on $T$ from its root $r$ while using an array $A$ to maintain the vertices discovered but not visited yet; whenever we visit a node, $A$ contains only the ordered nodes on the path from $r$ to this node.  

Suppose we are about to visit the vertex $v$. Let $\nu$ be the parent vertex of $v$; 
$\nu$ is the previous vertex of $v$ in $A$ and it has not been visited yet. We continue the traversal when $e(v,\nu)$ contains no medians of uncertain points. 
Otherwise, we process $e(v,\nu)$ as follows. For each $P_i$ with its median in $e(v,\nu)$, 
we first compute $w_i\Ed(P_i,p^*_i)$ by performing an expected-distance query. If $w_i\Ed(P_i,p^*_i)>\lambda$ then we skip $P_i$ since $x^\lambda_i$ does not exist. 
Suppose $w_i\Ed(P_i,p^*_i)\leq\lambda$. We then compute and check $w_i\Ed(P_i,\nu)$: If $w_i\Ed(P_i,\nu)>\lambda$ then $x^\lambda_i$ is in $e(v,\nu)$, and otherwise, it is in path $\pi(\nu,r)$. For the first case, perform an edge-function query for index $i$ and 
edge $e(v,\nu)$ to find (the entry of the representation of) function $w_i\Ed(P_i,x)$ for $x\in e(v,\nu)$ in the data structure and then solving $w_i\Ed(P_i,x) = \lambda$ derives 
$x^\lambda_i$ in $O(\log m_i)$ time. 
For the second situation, we find $x^\lambda_i$ on path $\pi(\nu,r)$ as the above described 
by a binary search on $\pi(\nu,r)$ with $O(\log M)$ expected-distance queries 
and $O(1)$ edge-function queries, which takes $O(\log^2 M)$ time. 
Hence, $x^\lambda_i$ can be found in $O(\log^2 M)$ time. 

Compute $x^\lambda_i$ as above for each median $p^*_i$ during a traversal of $T$, 
which takes $O(M+n\log^2 M)$ in total. Finally, append the root $r$ to $Q^\lambda$.  
As a result, with $O(M\log M)$ preprocessing work, $Q^\lambda$ can be computed in 
$O(M + n\log^2 M)$ time.  

\begin{lemma}\label{lem:computingQlambda}
    With $O(M\log M)$ preprocessing, $Q^\lambda$ can be computed in $O(M+n\log^2M)$ time. 
\end{lemma}

\subsubsection*{The second step.} 
Given any point $y$ of $T$, the \textit{coverage-counting query} is to determine the number of uncertain points $y$ covers under $\lambda$. We shall construct in the below the second data structure to answer the coverage-counting query. 

For the discrete setting, \cite{ref:WangCo19} constructs a dynamic data structure to report all uncertain points covered by a given query point (under $\lambda$)—termed a \emph{coverage-reporting} query—by repeatedly finding and deleting the uncertain point with the smallest weighted expected distance to the query point on the data structure. However, this data structure does not support \emph{coverage-counting} queries. For our purposes, we establish the following results for the coverage-counting query. 

\begin{lemma}\label{lem:countingquerydatastructure}
    One can build a data structure in $O(M\log M\log n)$ time that answers the coverage-counting query in $O(\log M\log n)$ time.  
\end{lemma}
\begin{proof}
    Consider the connector-bounded decomposition of $T$ for the continuous setting. As in the proof of Lemma~\ref{lem:distancequerydatastructure}, we construct the information lists $H(u)$, $H(u,c^u_1)$, $H(u,c^u_2)$, $Y(u)$, $Y(u,c^u_1)$ and $Y(u,c^u_2)$ for all nodes $u$ of $\Gamma$, and list $S(\mu)$ for all its leaf nodes. To answer the coverage-counting query, we consider the coverage-counting query for any node $u\in\Gamma$ that asks for the number of uncertain points with indices in $Y(u)$ that are covered by a given point in $T(u)$, 
    and the coverage-counting query for any leaf node $\mu$ that asks for the number of uncertain points with indices in $H(\mu)$ covered by a given point in edge $T(\mu)$.
    
    \begin{itemize} 
    \item For any node $u$ of $\Gamma$, let $x$ be any point of $T(u)$. 
    Let $a_x$ denote the distance of $x$ to ($x$'s closest point in) path $\pi(c^u_1, c^u_2)$, and $b_x$ denote the distance from $x$'s closest point on $\pi(c^u_1, c^u_2)$ to the connector $c^u_1$ of $T(u)$. Observe that for each index $i\in Y(u)$, 
    $\Ed(P_i,x) = a_x + [F_i(T(u,c^u_1)) -F_i(T(u,c^u_2))]\cdot b_x + F_i(T(u,c^u_1))\cdot d(c^u_1, c^u_2) + D_i(c^u_1, T(u,c^u_1)) + D_i(c^u_2, T(u,c^u_2))$, 
    which is a linear function in the $(a_x, b_x, z)$-space.  
    
    Consider the intersection line of plane $z = \lambda$ and $z= w_i\Ed(P_i, x)$ 
    in the $(a_x, b_x, z)$-space. Let $\eta_i$ be its projection line onto the $(a_x,a_y)$-plane. We have that in the $(a_x,a_x)$-plane, $w_i\Ed(P_i, x)\leq\lambda$ at any point not above $\eta_i$ and $w_i\Ed(P_i, x)>\lambda$ at any point above $\eta_i$, or the reverse holds. Clearly, to determine whether a given point $y\in T(u)$ covers $P_i$, 
    it requires to determine whether the closed half-plane corresponding to $w_i\Ed(P_i,x)\leq\lambda$ contains point $(a_{y}, b_{y})$ in the $(a_x, b_x)$-plane. 

    Let $\mathcal{H}_u$ be the set of lines $\eta_i$ for all indices $i\in Y(u)$ such that $w_i\Ed(P_i, x)\leq\lambda$ at any point below or on $\eta_i$. 
    Let $\mathcal{L}_u$ be the set of lines $\eta_j$ for all indices $j\in Y(u)$ such that $w_j\Ed(P_j, x)\leq\lambda$ at any point above or on $\eta_j$. 
    To answer the coverage-counting query for a given point $y\in T(u)$ w.r.t. $Y(u)$, 
    it suffices to count lines in $\mathcal{H}_u$ that are not below the point $(a_y, b_y)$, and lines in $\mathcal{L}_u$ that are not above point $(a_y, b_y)$. 
    The problem of counting lines not above (or not blow) a given point 
    in the 2D plane is dual to the half-plane range-counting problem. 
    We can construct the static 2D half-plane range-counting data structure~\cite{ref:ChazelleTh85} respectively on $\mathcal{H}_u$ and $\mathcal{L}_u$ 
    such that with $O(|\mathcal{H}_u|\log |\mathcal{H}_u| + |\mathcal{L}_u|\log |\mathcal{L}_u|)$-time preprocessing work, the number of lines in $\mathcal{H}_u$ (resp., in $\mathcal{L}_u$) that are not above (resp., not below) any query point $(a_y, b_y)$ in the $(a_x, b_x)$-plane can be known in $O(\log |\mathcal{H}_u|)$ (resp., $O(\log |\mathcal{L}_u|)$) time. 

    Moreover, for any point $y\in T(u)$, $a_y$ and $b_y$ can be determined in $O(1)$ time as follows. Recall that connector $c^u_1$ is the root of $T(u)$. Observe that if $d(y, c^u_1) + d(y, c^u_2) = d(c^u_1, c^u_2)$ then $y\in \pi(c^u_1,c^u_2)$, and otherwise, $y$ is not in $\pi(c^u_1, c^u_2)$; clearly, for either case, $(a_y, b_y)$ can be obtained in constant time.

    \item For any leaf node $\mu$ of $\Gamma$, consider the coverage-counting query for all uncertain points with indices in $H(\mu)$. For each $i\in H(\mu)$, solving $\Ed(P_i,x)\leq\epsilon$ generates a closed interval on edge $T(\mu)$, called the \textit{feasible} interval of $P_i$ on edge $T(u)$. To answer the query, it 
    suffices to count the number of feasible intervals in edge $T(\mu)$ 
    that contains the query point of edge $T(\mu)$. Construct the interval tree on all these feasible intervals in $O(|H(\mu)|\log |H(\mu)|)$ time; then the number of feasible intervals on $T(\mu)$ that contains the query point can be known in $O(\log |H(\mu)| =\log n)$ time by performing a counting query on the interval tree. 
    \end{itemize}
    
    We are now ready to discuss how to solve the coverage-counting query for any given point $y\in T$. 
    
    As preprocessing, we find set $\mathcal{H}_u$ and $\mathcal{L}_u$ for each node $u$: For each $i\in Y(u)$, compute the intersection line $\eta_i$ of $z = \lambda$ and $z=w_i\Ed(P_i,x)$ and identify which set of $\mathcal{H}_u$ and $\mathcal{L}_u$ line $\eta_i$ belongs to; all these operations can be done in $O(|Y(u)|)$ time. Next, we construct the static 2D half-plane range-counting data structure~\cite{ref:ChazelleTh85} respectively on $\mathcal{H}_u$ and $\mathcal{L}_u$ in $O(|Y(u)|\log |Y(u)|)$ time. Moreover, for each leaf node $\mu\in\Gamma$, we compute the feasible intervals on $T(\mu)$ by solving $w_i\Ed(P_i,x)=\lambda$ for all indices $i\in H(\mu)$ in $O(|H(\mu)|\log M)$ time, and then construct the interval tree on all feasible intervals in $O(|H(\mu)|\log |H(\mu)|)$ time. Because the total size of set $Y(u)$ for all nodes of $\Gamma$ is $O(M\log M)$ and that of set $H(u)$ for all leaf nodes is $O(M)$, the preprocessing work takes $O(M\log M\log n)$ time in total. 

    Given any point $y$ of $T$, consider the path from the root $\gamma$ to the leaf $\mu$ in $\Gamma$ where edge $T(\mu)$ contains $y$, which can be found in $O(\log M)$ time. Recall that the union of set $H(\mu)$ and sets $Y(u)$ for all nodes of this path is the index set of all uncertain points of $\calP$. To answer the coverage-counting query for $y$, it is sufficient to consider the coverage-counting query respectively for set $Y(u)$ of each node $u$ of this path and $H(\mu)$ of the leaf. For each node $u$ of this path, we first determine $a_y$ and $b_y$ of $y$ w.r.t. $T(u)$ in constant time and then perform in $O(\log n)$ time a counting query on the 2D half-plane range-counting data structure; for the leaf node, we perform a counting query on the interval tree in $O(\log n)$ time; last, summing the returned values of the counting queries on all nodes of the path derives the number of uncertain points in $\calP$ that are covered by the query point $y$. 
    There are $O(\log M)$ nodes on the path and we spend $O(\log n)$ time on processing each node of the path; so the coverage-counting query can be answered in $O(\log M\log n)$ time. 

    In summary, with $O(M\log M\log n)$ preprocessing time, the coverage-counting query can be answered in $O(\log M\log n)$ time. \qed
\end{proof}

Recall that the second step of the feasibility test performs a coverage-counting query for each point in $Q^\lambda$ to determine whether any point covers at least $k$ uncertain points under $\lambda$. By Lemma~\ref{lem:countingquerydatastructure}, after constructing the data structure in $O(M\log M\log n)$ time, we can decide in $O(n\log M\log n)$ time whether $Q^\lambda$ contains a point covering $k$ uncertain points.

\subsection{Computing $\lambda^*$}\label{subsec:optimization}
Recall that $\lambda^*\in\Lambda$ where $\Lambda$ consists of the (optimal) one-center 
objective values for every pair of uncertain points and $w_i\Ed(P_i,p^*_i)$ for all $i\in [n]$. To find $\lambda^*$, we first determine set $\Lambda$. As shown in Subsection~\ref{subsec:computemedians}, values $w_i\Ed(P_i,p^*_i)$ for all $i\in [n]$ can be found in $O(M\log M)$ time. It remains to compute the (optimal) one-center objective values for every pair of uncertain points. 

Consider any two uncertain points $P_i$ and $P_j$ of $\calP$. As analyzed in Section~\ref{sec:prelimiary}, their center $x^*_{i,j}$ is in path $\pi(p^*_i, p^*_j)$, and is determined by the lowest point of the upper envelope of functions $w_i\Ed(P_i,x)$ and $w_j\Ed(P_j,x)$ for $x\in\pi(p^*_i, p^*_j)$. This lowest point is the unique intersection of the two functions where their slopes have opposite signs, and if no such intersection exists, it is the minimum of whichever of $w_i\Ed(P_i,x)$ and $w_j\Ed(P_j,x)$ has the greater minimum. 
With the assistance of Lemma~\ref{lem:distancequerydatastructure}, 
we can find the centers for all pair of uncertain points in $O(n^2\log M\log n)$ time. 

\begin{lemma}\label{lem:computingLambda}
    With $O(M\log M)$-time preprocessing, set $\Lambda$ can be computed in $O(n^2\log n\log M)$ time. 
\end{lemma}
\begin{proof}
    First, we apply Lemma~\ref{lem:computingmedians} to compute all medians in $O(M\log M)$ time. Then we find the minimum subtree $T^*$ of $T$ that spans all medians as follows: 
    For each index $i\in [n]$, if $p^*_i$ is not at a vertex, join it as a vertex into $T$; 
    which generates a tree $T'$. Note that any point of $T'$ corresponds to an unique 
    point of $T$ and vice versa; by maintaining cross-links while constructing $T'$, 
    for any point of $T'$, we can find its unique point of $T$-and vice verse-in constant time. Find the minimum subtree of $T'$ that spans all medians (vertices) in $O(M)$ time, 
    and let $T^*$ be this subtree. Note than $|T^*|$ is $O(M)$ rather than $O(n)$. 
    
    Choose any vertex of $T^*$ as the root, denoted by $\beta$. 
    Then, construct a lowest common ancestor query data structure~\cite{ref:BenderTh00,ref:HarelFa84} on $T^*$ in $O(n)$ time. 
    For each vertex $v$ of $T^*$, we compute the depth length $\delta(v,\beta)$, 
    i.e., the number of edges of the path $\pi(v,\beta)$ of $T^*$, which can done 
    totally in $O(M)$ time by a depth-first-traversal on $T^*$ starting from $r$. 
    Last, we build a level ancestor query data structure~\cite{ref:BenderTh04} on $T^*$ 
    such that given any vertex of $v\in T^*$ and any integer $t\in [\delta(v, \beta)]$, 
    the ancestor of $v$ at depth $t$ in constant time. 
    The total time of the above preprocessing work is $O(M\log M)$. 

    Consider any two uncertain points $P_i$ and $P_j$. We present an algorithm that computes their center $x^*_{i,j}$ in $O(\log^2 M)$ time, after which $Ed(x^*_{i,j}, P_i)$ can be computed in $O(\log M)$ time by Lemma~\ref{lem:distancequerydatastructure}. 

    Observe that $x^*_{i,j} = p^*_j$ if $w_j\Ed(P_j, p^*_j)\geq w_i\Ed(P_i, p^*_j)$ and $x^*_{i,j} = p^*_i$ if $w_i\Ed(P_i, p^*_i)\geq w_j\Ed(P_j, p^*_j)$. 
    Values $w_j\Ed(P_j, x)$ and $w_j\Ed(P_j, x)$ respectively at $x= p^*_i$ and $x= p^*_j$ can be computed in $O(\log M)$ time. Then, we determine in constant time whether $x^*_{i,j}$ is at one of $p^*_i$ and $p^*_j$ and if yes, find $x^*_{i,j}$ in constant time. 
    Otherwise, we proceed with $O(1)$ binary searches to find $x^*_{i,j}$ respectively on path $\pi(p^*_i, c_{i,j})$ and $\pi(p^*_j, c_{i,j})$, where $c_{i,j}$ is the lowest common ancestor of $p^*_i$ and $p^*_j$ and can be find in $O(1)$ time. 

    For $\pi(p^*_i, c_{i,j})$, we first find the middle edge of $\pi(p^*_i, c_{i,j})$; 
    this edge is incident to the ancestors of $p^*_i$ with depth $\lfloor\frac{\delta(p^*_i,\beta)+ \delta(c_{i,j},\beta)}{2}\rfloor$ and $\lceil\frac{\delta(p^*_i,\beta)+ \delta(c_{i,j},\beta)}{2}\rceil$, which can be found in constant time by two queries on the level ancestor data structure. Next, we determine function $w_i\Ed(P_i,x)$ and $w_j\Ed(P_j,x)$ for $x$ in this middle edge in $O(\log M)$ time by Lemma~\ref{lem:distancequerydatastructure}. 
    If the two functions intersect then $x^*_{i,j}$ is in the edge and it can be found in $O(1)$ time; so we finish the algorithm. 
    Otherwise, we proceed to find $x^*_{i,j}$ recursively in the subpath of of $\pi(p^*_i, c_{i,j})$ that contains $x_{i,j}$ and has at most a half of edges of $\pi(p^*_i, c_{i,j})$.  Each iteration of the binary search takes $O(\log M)$ time, so it totally takes $O(\log n\log M)$ time. 

    If $x^*_{i,j}$ is not in $\pi(p^*_i, c_{i,j})$ ($w_j\Ed(P_j, x)$ and $w_j\Ed(P_j, x)$ do not intersect for $x\in \pi(p^*_i, c_{i,j})$), then we do a binary search on $\pi(c_{i,j}, p^*_j)$ to find $x^*_{i,j}$ in $O(\log n\log M)$ time. Consequently, with $O(M)$-time preprocessing, the center of any two uncertain points can be computed in $O(\log n\log M)$ time. 

    In summary, after an $O(M\log M)$-time preprocessing work, one can compute the centers of all $O(n^2)$ pairs of uncertain points in $O(M + n^2\log n\log M)$. 
    Last, computing $\max\{w_i\Ed(P_i,x^*_{i,j}), w_j\Ed(P_j,x^*_{i,j})\}$ for each pair of uncertain points generates in $O(n^2\log M)$ time set $\Lambda$. 
    Thus, the lemma holds. \qed  
\end{proof}

Our algorithm for computing $\lambda^*$ is as follows: First, find set $\Lambda$ in $O(M\log M+n^2\log n\log M)$ time; second, sort $\Lambda$ in $O(n\log n)$ time; third, perform a binary search on $\Lambda$ to find $\lambda^*$ with $O(\log n)$ calls on Lemma~\ref{lem:feasibilitytest}, which takes totally in $O(M\log M\log^2 n + n\log^2 M\log n)$ time. 

Recall from Subsection~\ref{sec:prelimiary} that reducing the given problem to an edge-constrained instance takes $O(\vert{}T\vert{} + M)$ time, and the preprocessing mentioned there runs in $O(M\log M)$ time; together with the $O(M\log M)$ preprocessing for the feasibility test, we obtain the following result.

\begin{theorem}\label{the:continuousesetting}
    The partial one-center problem on trees can be solved in $O\bigl(|T|+ M\log M\log^2 n + n\log^2M \log n + n^2\log n\log M\bigr)$ time. 
\end{theorem}

\subsection{The Discrete Case}\label{subsec:discretecase}
Recall that in the discrete setting, each $P_i\in\calP$ may appear in any of $m_i$ single points (locations). The vertex-constrained case happens when every location of uncertain points is at a vertex of $T$ and every vertex holds at least one location. As established in Section~\ref{sec:reduction}, any discrete instance can be reduced to a vertex-constrained instance in $O(|T| + M)$ time; we therefore focus on the vertex-constrained case below. 

For any index $i \in [n]$ and any path $\pi$ of $T$, the function $\Ed(P_i, x)$ for $x \in \pi$ is convex and piecewise linear of complexity $O(m_i)$, and in particular is linear on every edge. Because the discrete version is a special case of the continuous version, Corollary~\ref{cor:locatemedianforedge}, Observation~\ref{obs:locatemedianforvertex}, and Observation~\ref{obs:candidatesofobjectivevalues} all carry over to the discrete version.

For the feasibility test, Observation~\ref{obs:centerset} also holds in the discrete setting. As shown in~\cite{ref:WangCo19}, all medians of the $n$ uncertain points can be computed in $O(M\log M)$ time, and a data structure can be built in $O(M\log M)$ time to support both edge-function queries and expected-distance queries in $O(\log M)$ time. Consequently, $Q^\lambda$ can be computed in $O(n\log^2 M)$ time after $O(M\log M)$ preprocessing. For the second step, we adapt the data structure of Lemma~\ref{lem:countingquerydatastructure} to support coverage-counting queries in the discrete setting.

Consider the connector-bounded decomposition $\Gamma$ of $T$ for the continuous setting. In $O(M\log M)$ time, we construct the lists $H(u)$, $H(u,c^u_1)$, $H(u,c^u_2)$, $Y(u)$, $Y(u,c^u_1)$, and $Y(u,c^u_2)$ for all nodes $u$ of $\Gamma$. For any node $u \in \Gamma$ and any index $i \in Y(u)$, $\Ed(P_i,x)$ for $x\in T(u)$ is linear in $a_x$ and $b_x$; for each leaf $\mu$ of $\Gamma$, $\Ed(P_i,x)$ on the edge $T(\mu)$ is linear (rather than piecewise of complexity $O(m_i)$). Building a 2D static half-plane range-counting data structure on the half-planes corresponding to $w_i\Ed(P_i,x) \le \lambda$—for indices $i \in Y(u)$ at each node $u$ and for indices $i \in H(\mu)$ at each leaf $\mu$—allows us to answer a coverage-counting query for any $i \in Y(u)$ and $y \in T(u)$ (at a node $u$) or any $i \in H(\mu)$ and $y \in T(\mu)$ (at a leaf $\mu$) in $O(\log n)$ time. It follows that with $O(M\log M\log n)$ preprocessing, a coverage-counting query on $\Gamma$ can be answered in $O(\log n\log M)$ time.

We thus obtain the following feasibility-test bound for the discrete version.

\begin{lemma}\label{lem:discretefeasibilitytest}
After $O(M\log M\log n)$ preprocessing, the feasibility test in the discrete setting runs in $O(n\log^2 M + M\log M\log n)$ time.
\end{lemma}

As shown in~\cite{ref:WangCo19}, $\Lambda$ can be computed in $O(M + n^2\log n\log M)$ time. Performing a binary search over the sorted set $\Lambda$ identifies $\lambda^*$, with running time dominated by the $O(\log n)$ invocations of Lemma~\ref{lem:discretefeasibilitytest} for the feasibility test. Accounting for the reduction time as well, the following theorem holds.

\begin{theorem}\label{the:discreteversion}
The discrete partial one-center problem can be solved in $O\bigl(|T|+ M\log M\log^2 n + n\log^2 M \log n + n^2\log n\log M\bigr)$ time.
\end{theorem}

\section{Solving The Path Version}\label{sec:path}
In this section, we present a faster algorithm for the case where $T$ is a path. 
We first give a faster feasibility test for the path version, and then present in Subsection~\ref{subsec:computinglambdaforpath} the algorithm for computing $\lambda^*$.

Given any $\lambda > 0$, the goal is to determine whether there is a point on the path that covers at least $k$ uncertain points under $\lambda$. By Observation~\ref{lem:pathdistancefunction}, solving $w_i\Ed(P_i,x) \le \lambda$ yields a single feasible interval on the path. With $O(M\log M)$-time preprocessing, for any given $\lambda > 0$, the feasible intervals for all $i\in [n]$ can be found in $O(\log M + n)$ time~\cite{ref:WangOn15}. Clearly, $\lambda$ is feasible if and only if some endpoint of these intervals belongs to at least $k$ feasible intervals; otherwise, every point on the path is contained in fewer than $k$ feasible intervals. After sorting all endpoints, the existence of such an endpoint can be decided in $O(n)$ time.

\begin{lemma}\label{lem:pathfeasibilitytest}
With $O(M\log M)$ preprocessing, the feasibility test for the path version can be performed in $O(n\log n + \log M)$ time.
\end{lemma}

\subsection{Computing $\lambda^*$}\label{subsec:computinglambdaforpath}
Assume that the path lies on the $x$-axis, and consider the functions $y = w_i\Ed(P_i,x)$ for all $i \in [n]$ in the $(x,y)$-plane. We are interested in the ascending order (by $x$-coordinate) of the intersections where the horizontal line $y = \lambda^*$ meets each chain of $w_i\Ed(P_i,x)$—equivalently, the ascending order of their inverse functions at $y = \lambda^*$. Our goal is to compute this order without knowing $\lambda^*$ in advance by using Lemma~\ref{lem:pathfeasibilitytest} to resolve comparisons, following the parametric-search paradigm~\cite{ref:MegiddoAn81,ref:ColeSl87}.

Because each function $w_i\Ed(P_i,x)$ consist of $O(m_i)$ parabolic pieces, two functions can have $O(M)$ intersections. To keep each comparison cheap, we first identify the two parabolas of each function that intersects $y = \lambda^*$. We then apply Cole's parametric search~\cite{ref:ColeSl87} to sort their inverse functions at $y = \lambda^*$, 
which also returns an interval $(\lambda_1, \lambda_2]$ such that the order is 
invariant for any $y \in (\lambda_1, \lambda_2)$ and $\lambda^* = \lambda_2$. 

\subsubsection*{Finding relevant parabolas.}
Let $Y$ be the set of $y$-coordinates of all breakpoints of $w_i\Ed(P_i,x)$ for all $i \in [n]$. After $O(M\log M)$-time preprocessing to determine all functions $w_i\Ed(P_i,x)$, we can collect $Y$ in $O(M)$ time. Sorting $Y$ and binary-searching it for the smallest interval $(y_1, y_2]$ including $\lambda^*$ (by $O(\log M)$ calls on Lemma~\ref{lem:pathfeasibilitytest}) takes $O(M\log M + n\log n\log M)$ time. 

Pick any $y' \in (y_1, y_2)$. For each $i\in [n]$, we find the decreasing and increasing parabolic pieces of function $w_i\Ed(P_i,x)$ intersecting $y = y'$ in $O(\log m_i)$ time, 
setting $L_i$ to the decreasing piece and $R_i$ to the increasing piece. 
Because $\lambda^*$ may equal $y_2$ and some index $j \in [n]$ may satisfy $y_2 = w_j\Ed(P_j, p^*_j)$ without intersecting $y = y'$, we repeat the above procedure at $y = y_2$ and assign $L_j$ and $R_j$ for any index $j$ not yet initialized. Each $t\in [n]$ whose $L_t$ and 
$R_t$ remain undefined after the two steps must satisfy $w_t\Ed(P_t, p^*_t) > y_2$; 
since such functions do not intersect $y = \lambda^*$, we discard them before sorting. 
Clearly, identifying all relevant parabolas takes $O(n\log M)$ time. 

\subsubsection*{Computing $\lambda^*$.}
For each $i \in [n]$, suppose the parabolic piece $L_i$ lies between the points $p^l_i$ and $q^l_i$, and the parabolic piece $R_i$ lies between the points $p^r_i$ and $q^r_i$. Define the function $L_i(x)$ as follows: for $x \in [x(p^l_i), x(q^l_i)]$, $L_i(x)$ follows the piece $L_i$, and otherwise its value is given by the line through $p^l_i$ and $q^l_i$. Likewise, define $R_i(x)$ so that for $x \in [x(p^r_i), x(q^r_i)]$, $R_i(x)$ follows the piece $R_i$, and otherwise its value is given by the line through $p^r_i$ and $q^r_i$. Clearly, $L_i(x)$ is continuous and monotonically decreasing, whereas $R_i(x)$ is continuous and monotonically increasing. It is self-evident that sorting the $x$-coordinates of the intersections between all relevant parabolas and the line $y = \lambda^*$ is equivalent to sorting the inverse functions of these defined functions at $y = \lambda^*$. 

For any $i,j \in [n]$, the functions $L_i(x)$ and $R_j(x)$ intersect at most once; the pieces $L_i$ and $L_j$ intersect at most twice unless one contains the other (in which case their relative order at $y = \lambda^*$ is immediate in $O(1)$ time), and the same holds for $R_i$ and $R_j$. Hence, we can resolve a comparison between two functions by invoking Lemma~\ref{lem:pathfeasibilitytest} on the $y$-coordinates of their $O(1)$ intersections in $O(n\log n + \log M)$ time. 

We apply Cole's parametric-search framework with $O(n)$ processors to sort the $O(n)$ inverse functions $L_i^{-1}(y)$ and $R_j^{-1}(y)$ at $y = \lambda^*$ in $O(\log n)$ parallel steps. In each parallel step, a constant-fraction weight of comparisons is resolved via $O(1)$ calls to Lemma~\ref{lem:pathfeasibilitytest}, together with $O(n)$ overhead to compute pairwise intersections and the weighted median of their $y$-coordinates. This yields the sorted order at $y = \lambda^*$—and hence $\lambda^*$—in $O\bigl((n\log n + \log M)\log n\bigr)$ time.

Combining the $O(M\log M)$ preprocessing with the steps above, computing $\lambda^*$ takes $O(M\log M + n\log^2 n)$ time.

\begin{theorem}\label{the:pathversion}
The path version can be solved in $O(M\log M + n\log^2 n)$ time.
\end{theorem}

\section{The Reduction}\label{sec:reduction}
In the discrete case, each uncertain point $P_i$ may appear at any of $m_i$ single points on $T$ with given probabilities. A \emph{vertex-constrained} instance arises when every location of the uncertain points lies at a vertex of $T$ and every vertex of $T$ holds at least one location (though the center may still lie in the interior of an edge). By Observation~\ref{obs:expecteddistancefunction}, the center of any two uncertain points cannot lie in any subtree of $T$ free of any locations; hence, any instance of the one-center problem can be reduced to a vertex-constrained instance in linear time~\cite{ref:WangCo17,ref:WangCo19}, as reviewed below.

\subsubsection*{Reduction Review.}
First, insert a new vertex for each location that does not coincide with a vertex of $T$. 
Second, perform a depth-first search to iteratively remove degree-one vertices that hold no locations (i.e., empty leaves). Third, perform a depth-first search to iteratively contract each degree-two empty vertex by connecting its two neighbors directly. The resulting tree contains at most $M$ empty vertices. Finally, for each uncertain point, create at most $m_i$ zero-probability locations and assign each to a distinct empty vertex. This produces a tree $T'$ with $|T'| = O(M)$ and a set $\calP'$ of $n$ uncertain points such that every location is at a vertex and every vertex holds at least one location.

This reduction and its equivalence also extend to the discrete version of our problem (the general discrete one-center problem) by Observations~\ref{obs:expecteddistancefunction} and~\ref{obs:candidatesofobjectivevalues}. 

For the continuous version—where each location of $P_i$ is an interval inside an edge of $T$—an \emph{edge-constrained} instance is one in which every edge contains at least one appearance interval. For the same reason, we can reduce any continuous instance to an edge-constrained instance analogously: first, iteratively remove degree-one vertices whose incident edges contain no appearance intervals (empty edges); second, iteratively eliminate each degree-two vertex by directly joining its two incident edges, merging their lists of appearance intervals, and updating the interval endpoints on the merged edge. At this point, at most $M$ edges of the resulting tree lack appearance intervals. We then introduce $O(m_i)$ zero-probability appearance intervals—each of length equal to the minimum edge length—for each $P_i \in \calP$ and assign each to a distinct empty edge. Let $T'$ and $\calP'$ denote the resulting tree and set of uncertain points. Clearly, solving the partial one-center problem on $T$ with respect to $\calP$ is equivalent to solving it on $T'$ with respect to $\calP'$.

\begin{lemma}\label{lem:treereduction}
The continuous case can be reduced to an edge-constrained instance in $O(|T|+M)$ time, and the discrete case can be reduced to a vertex-constrained instance in $O(|T|+M)$ time.
\end{lemma}



\end{document}